# Phonon-dressed polaritons in self-hybridized 2D lead-halide perovskite microcrystal cavities

*Vincenzo Caligiuri[1]‡*, Lin-Han Li[2.3]‡, Jin-Yang Lou[2,3§], Martina Borreani[4,5], Alexander Schleusener[4], Sudhir K. Saini,[4] Miao-Ling Lin,[2,3]* Ping-Heng Tan[2,3] and Roman Krahne[4]**

[1] Dipartimento di Fisica, Università della Calabria, Cosenza, Italy

[2] State Key Laboratory of Semiconductor Physics and Chip Technologies, Institute of Semiconductors, Chinese Academy of Sciences, 100083 Beijing, China

[3] Center of Materials Science and Optoelectronics Engineering, University of Chinese Academy of Sciences, 100049 Beijing, China.

[4] Optoelectronics Research Line, Istituto Italiano di Tecnologia (IIT), Via Morego 30, 16163 Genoa, Italy

[5] Dipartimento di Chimica e Chimica Industriale, Università degli Studi di Genova, Via Dodecaneso, 31, 16146 Genova, Italy

**Abstract.** Strong light-matter interaction in semiconductor cavities gives rise to polaritons, hybrid quasiparticles that combine photonic and excitonic character [1, 2]. The incorporation of lattice vibrations into these hybrid states offers exciting opportunities for engineering light–matter interactions. The formation of phonoritons, coherent hybrid excitations involving photons, excitons, and phonons, requires resonant coupling between polariton states mediated by phonons [3]. Despite theoretical predictions and recent experimental demonstrations in engineered semiconductor microcavities[4], the emergence of phonoritonic states in self-hybridized, single-material semiconductor cavities remains an open challenge.

We investigate polaritons in two-dimensional lead-halide perovskite microcrystals with nearly perfectly flat surfaces that form self-hybridized photonic cavities [5]. We derive the dispersion of the complex refractive index based on oscillations measured in reflectance, and corroborate the appearance of an excitonic Reststrahlenband by scattering matrix method calculations[6, 7]. We find that the obtained dispersions fail to describe the resonances above the band edge observed in the reflectance, and develop a Jaynes-Cummings Hamiltonian model implementing phonon-dressed excitons that reproduces our experimental data. Focusing the Hamiltonian modeling on specific polaritonic branches provides detailed insights into the mixing of phonons, excitons and photons in the polaritonic states. For thin microcrystals, the cavity resonances approach the band edge exciton energy, and the polariton splitting becomes compatible with prominent phonon frequencies, which fulfils the requirement for phonoriton generation. We observe an ultimate mode splitting that we model with phonon-dressed polaritons, which represents the first observation of phonoritons in a single material cavity system. This finding opens new horizons in light-matter coupling, because it enables mixing of resonances from the visible (photons, excitons) with the terahertz (phonon) range.

## Introduction

Complex many-body interactions in materials can often be conveniently described by quasiparticles, such as excitons consisting of bound electron-hole pairs in semiconductors, plasmons describing collective charge oscillations in metals, or polaritons that address coupled light-matter states in photonic cavities. Quasiparticles like phonoritons are more exotic and rarely observed, because they have the fascinating feature of coupling resonances from very diverse frequency ranges (**Figure 1A**). Early predictions of phonoritons date back to the 1980s,[8] however their realization has remained elusive, in particular for systems where excitons and phonons stem from the same material. Phonoritons can emerge if the exciton-polariton splitting matches the energy of the phonons in the cavity, and relaxation times are sufficiently long to allow for coherent coupling. Rubio and coworkers[3] proposed monolayer hexagonal boron nitride (h-BN) embedded in an optical cavity as a system that could manifest phonoritons and calculated their dispersions. And recently a highly sophisticated architecture that enabled coupling of two confined polariton Bose-Einstein condensates with externally generated GHz phonons in a common cavity environment has been realized using optomechanical strong coupling.[4] However, the great challenge to demonstrate phonoritons in a single host material system remains open. Two-dimensional layered metal halide perovskites could be a promising material in this respect, due to the strong exciton confinement and binding energies, the large range of phonon resonances present in these soft materials, and the strong exciton-phonon coupling. These properties make them highly attractive for light emission and lasing, [9-15] and their hybrid organic-inorganic structure provides ample opportunities to tailor their optical properties and radiative recombination dynamics. [16-19] The soft lattice consisting of alternating inorganic metal-halide octahedra planes with organic molecules allows for distortions induced by the type of organic cations, and transient lattice deformation caused by the light induced exciton (polarons). [20-25] In the radiative recombination process, exciton-phonon coupling plays a vital role, leading to emission with preferred in-plane polarization, and to the appearance of phonon replicas of optical transitions in absorption and photoluminescence spectra.[26-28] Strong dielectric and quantum confinement results in high exciton binding energies of the order of hundreds of meV, and the high refractive index of 2D lead-halide perovskites favors strong-light matter interaction.[2, 29-31] In particular, highly homogeneous slabs of 2D perovskites can act themselves as optical cavities and lead to self-hybridization of the photonic cavity modes with the band edge exciton levels. Such self-hybridized exciton polaritons observed in reflectance and photoluminescence measurements have been reported, with Rabi splittings reaching several hundred meV.[1, 5, 32, 33] One peculiar property of the architecture, in which the semiconductor light emitting material itself forms the optical cavity, is the strong non-linearity of the complex refractive index at the band gap.[34-36] This has several interesting implications: a strong increase of the dielectric permittivity from low energy towards the band gap leads to a pronounced decrease in group velocity of the light, which can enable an excitonic stop band [7], and the abnormal dispersion near the band edge features a frequency range with negative real part of the dielectric permittivity that resembles an excitonic Reststrahlenband. [6] Such pronounced dielectric dispersion substantially modifies the optical cavity modes and the resulting exciton–polariton resonances. An intriguing question is how the coupling of excitons to lattice vibrations further modifies the polaritonic states in this self-hybridized architecture, particularly in the vicinity of the excitonic Reststrahlenband.

In this work, we investigate the reflectance and photoluminescence of single 2D lead iodide perovskite microcrystals that act as efficient self-hybridized optical cavities (**Figure 1B**). We observe an extremely large number of cavity modes in microcrystals with micrometer thicknesses, from which we calculate the complex refractive index of the microcrystals using a Cauchy-Lorentz oscillator model. With this approach we obtain the Reststrahlenband and the Rabi splitting of the optical response. [37] We then apply a quantum mechanical model using the Jaynes-Cummings Hamiltonian that provides insights into the different photonic and excitonic contributions, and extend this approach to phonon-dressed polaritons. In particular, we address a series of microcrystal cavities with thicknesses in the submicron range that exhibit differing detuning with the exciton energies. Their reflectance spectra feature characteristic dips in vicinity of the Reststrahlenband that we attribute to phonon-dressed exciton-polaritons. We obtain accurate fitting of these dips by considering phonon energies of few tens of meV that correspond well with the results from our Raman and PL experiments. [36] When the photonic cavity mode sustained by the microcrystals is well tuned to the exciton energies we observe an additional mode splitting that we associate to the interaction of a phonon-dressed polariton with the exciton, which represent the characteristic property of phonoritons. [3]

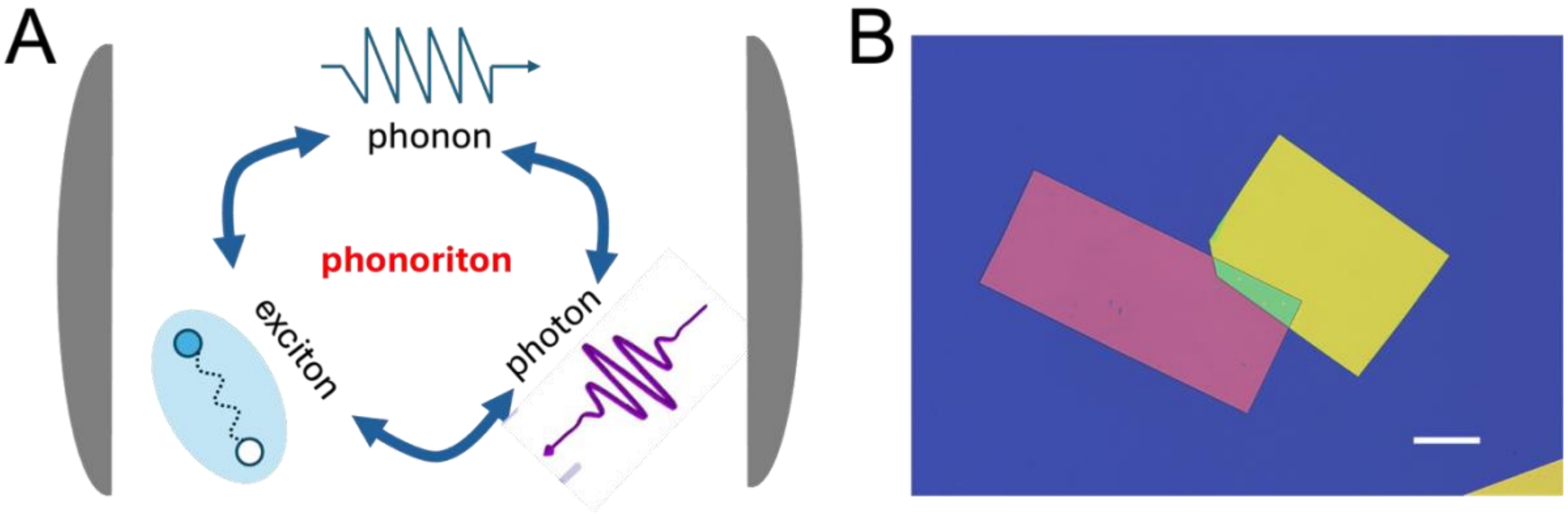

**Figure 1. Three-particle interaction in self-hybridized 2D perovskite cavities.** A) Scheme illustrating the coupling of three quasiparticles (exciton, photon and phonon) in a cavity that results in phonon-dressed polaritons (phonoritons). B) Optical microscope image of 2D perovskite microcrystals that form photonic cavity slabs. Scale bar is 50 µm.

## Results & Discussion

We fabricate rectangular 2D $PEA_2PbI_4$ (PEPI) microcrystals with extremely high thickness homogeneity and very smooth surfaces (**Figure 1B and Figure 2A**) by a recrystallization method as reported in our previous work. [33] The optical properties of our microcrystals are shown in **Figure S1** and in good agreement with literature. [38] At low temperature we observe emission peaks at the band edge that can be attributed to the excitonic levels as discussed in refs. [37, 39, 40]. In linearly polarized measurements, we find a shift of the PL peak of ca 2-3 meV with respect to the orthogonal in-plane directions along the microcrystal edges, which can be correlated to the excitonic fine structure splitting along the different octahedral lattice directions (**Figure S2**). Furthermore, the PL spectra feature a second, weaker PL peak that is red-shifted by approximately 30 meV from the main emission peak, which can be assigned to phonon-assisted transitions. [20, 38]

We investigate the optical response of the self-hybrized 2D perovskite cavities by microreflectance and photoluminescence experiments performed on single microcrystals at cryogenic temperatures (T=4K), and with defined in-plane polarization of the light.

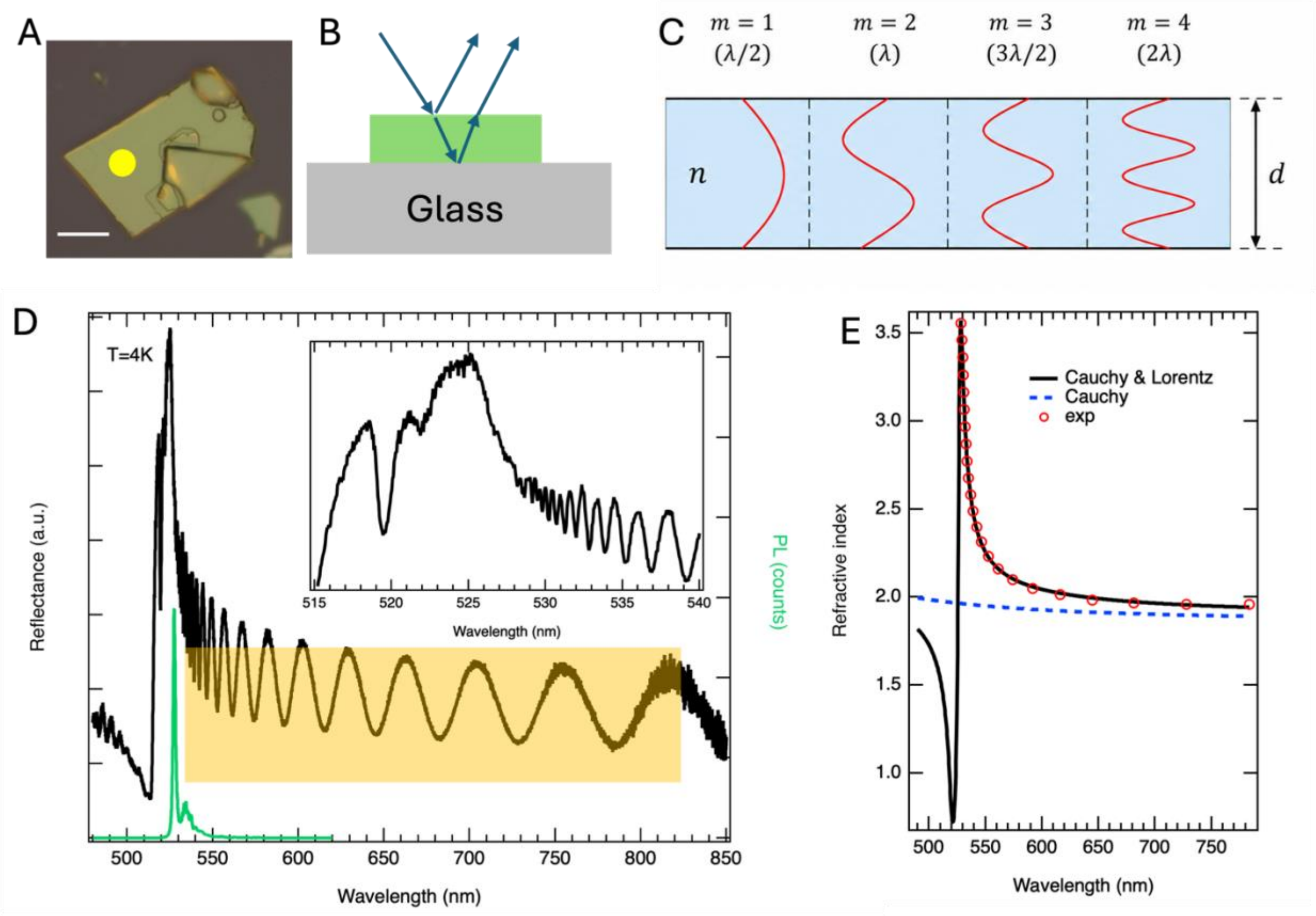

**Figure 2. Photonic cavity effects in $PEA_2PbI_4$ single microcrystals.** A) Optical image of one investigated microcrystal. B) Scheme of the illumination and reflectance geometry. C) Illustration of the interference effect and mode index in the microcrystal slab. D) Reflectance spectra measured from a single microcrystal manifesting pronounced oscillations in intensity in the range from 530 – 800 nm. The inset shows the region near the band gap on an enlarged scale, and the orange marked region indicates the spectral range for which the material was considered transparent to obtain the Cauchy dispersion. E) Real part of the refractive index in the microcrystal slab calculated from the position of the reflectance minima (red open circles) with the Cauchy (blue dashed line) and Cauchy & Lorentz (black line) fitting of the data.

**Figure 2D** shows a reflectance spectrum measured from a diffraction limited (micron-size) spot of a microcrystal with thickness of 2.5 µm as depicted by the optical microscope image in A). The microcrystal acts as 2D slab that features Fabry-Perot reflections as illustrated in **Figure 2B-C**. Accordingly, the reflectance spectrum manifests oscillations due to reflection at the extremely smooth top and bottom surfaces of the microcrystal (**Figure 2D**), and these oscillations are present up to the band edge (that is around 510 nm) without any significant attenuation. Similar intensity oscillations can be observed in the photoluminescence (PL) spectrum (see also **Figure S2A**).

Reflectance and PL spectra of a second microcrystal with smaller thickness of 1 µm that show similar behavior are reported in **Figure S2B**.

The oscillations in the reflectance spectra in **Figure 2D** originate from the interference that occurs in the dielectric slab that the microcrystal constitutes. From the interference condition at the minima the refractive index can be expressed as:

$$n(\lambda_m) = \frac{(m+\phi)\,\lambda_m}{2d}\,, \tag{1}$$

where d is the slab thickness and $\phi$ is an effective phase offset (set to zero in the following).

In a dielectric slab that is entirely formed by the semiconducting emitter material, the refractive index far below the band edge (orange marked range in Figure 2D) will slowly vary with the wavelength, and we describe this background by a Cauchy expansion [36] of the form:

$$n_b(\lambda) = A + \frac{B}{\lambda^2} + \frac{C}{\lambda^4}, \tag{2}$$

with A, B, C fitting parameters. The dielectric function describing this background is then

$$\varepsilon_b(\lambda) = n_b^2(\lambda), \tag{3}$$

To describe the excitonic contribution, we add a Lorentz-oscillator term to the dielectric function that we express in energy units $E$ (eV):

$$\varepsilon_{\text{tot}}(E) = \varepsilon_b\big(\lambda(E)\big) + \varepsilon_{\text{ex}}(E), \qquad \varepsilon_{\text{ex}}(E) = \xi\, \frac{E_L^2 - E_T^2}{E_T^2 - E^2 + i\,\Gamma\,E}. \tag{4}$$

Here, $E_T$ is the transverse exciton resonance (pole), $E_L$ is the longitudinal exciton energy governing the longitudinal-transverse splitting via $(E_L^2 - E_T^2)$, $\Gamma$ is the damping constant controlling linewidth and absorption strength, and $\xi$ is a dimensionless scaling parameter proportional to the effective oscillator strength of the resonance. From the data in **Figure 2D** we can obtain the full dispersion $n(\lambda)$ that describes the optical response of the PEPI microcrystals. The complex refractive index is then calculated as $\tilde{n}(E) = \sqrt{\varepsilon_{tot}(E)}$, and we obtain the dispersion of the real part by applying a global fitting of the series of minima in the reflectance spectrum (**Figure 2E** and Section 2 in the SI). The real and imaginary part of the dielectric permittivity derived from the complex refractive index are plotted in **Figure 3A,B**, and **Figure 3C** validates our refractive index/permittivity results by the excellent agreement of the experimental spectrum with the scattering matrix method (SMM) simulated spectrum based on the refractive index dispersion. **Figure 3A** evidences a spectral range where the real part of the dielectric permittivity becomes negative, and where an excitonic Reststrahlenband is formed as recently discussed in literature. [6, 7]

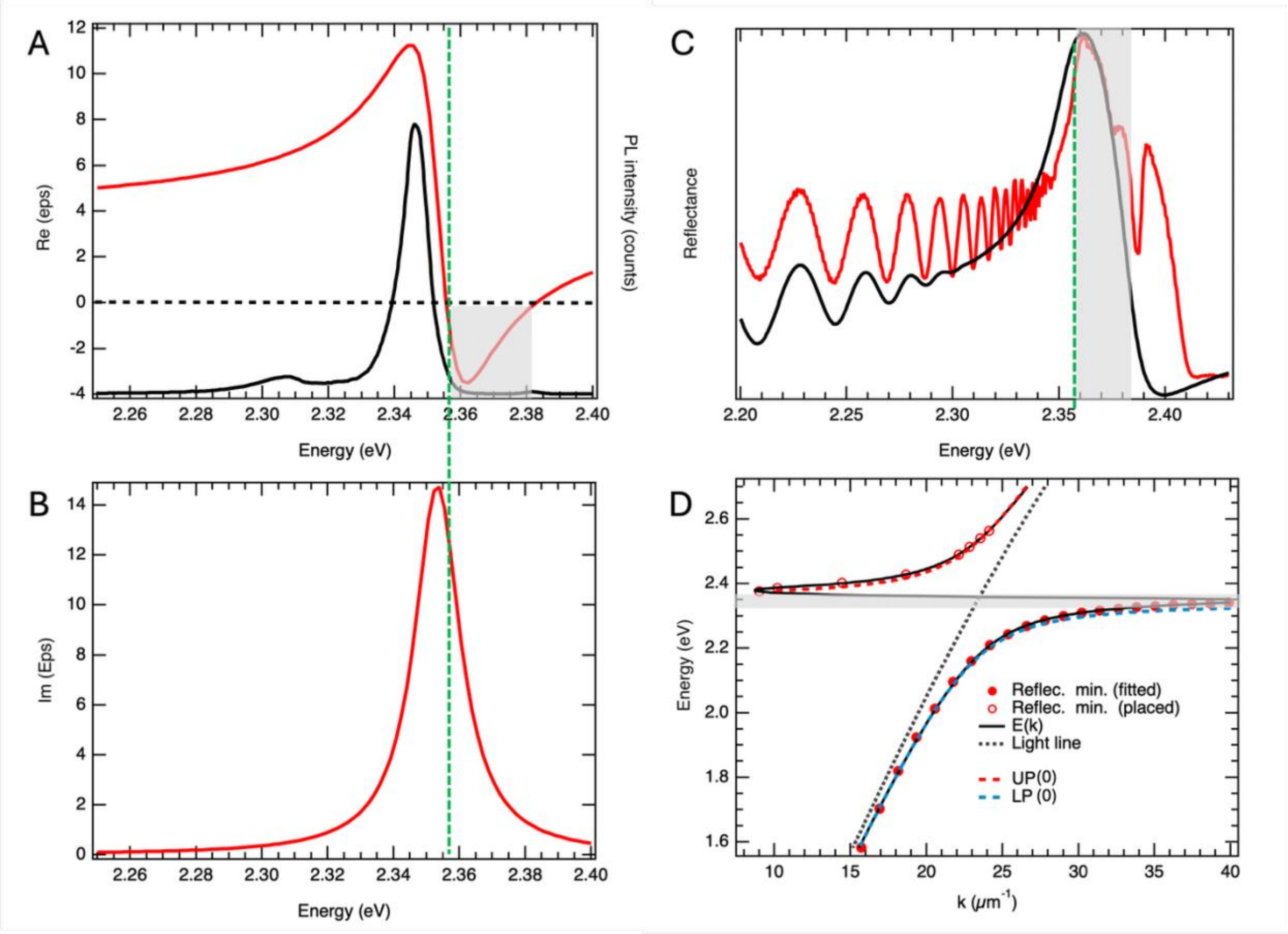

**Figure 3. Complex dielectric permittivity dispersion in 2D perovskite microcrystals.** A-B) Real and imaginary part of the dielectric permittivity derived from the Cauchy + Lorentz oscillator fitting of the reflectance minima measured in Figure 2D (more details are reported in Section 2 of the SI). A spectral range of negative real part of $\varepsilon_{tot}$ is evident in Figure 3A, and the PL intensity in this region is suppressed (see also **Figure S3** for data on $PEA_2PbBr_4$ MCs that feature clear PL suppression in the excitonic Reststrahlenband). C) SMM simulated reflectance spectrum (red) derived from the complex refractive index and MC dimensions plotted together with the experimental data (see Section 3 and **Figures S4 & S5** in the SI for more details). While the high reflectance caused by the Reststrahlenband and the Fabry-Pérot oscillation are well reproduced, the pronounced dip at 2.387 eV is not captured by the modeling. D) Model-derived E(k) polariton dispersion (black line) featuring a Rabi splitting of 360 meV. The experimental data points coinciding with the LP(0) branch are strictly derived from the minima in reflectance, while for the data points on the UP(0) branch (reflectance minima above the exciton energy) the $k$ value was taken to fit the UP dispersion. The LP(0) and UP(0) branches derived from the Hamiltonian analysis are displayed by the dashed light-blue and red lines. The grey-shaded rectangles in A,C,D mark the Reststrahlenband region.

From the dispersion of the refractive index in Figure 2E we can derive the energy diagram in momentum space $E(k)$ by applying $k(\lambda) = {2\pi}/{\lambda}\, n(\lambda)$ and $E(\lambda) = {hc}/{\lambda}$, where $h$ is Plancks constant, $c$ the velocity of light, and $\lambda$ the wavelength. The $E(k)$ dispersion plotted in **Figure 3D** features the familiar Rabi splitting originating from strong light-matter interaction with upper and lower polariton modes, and a light line that is slightly non-linear due to the Cauchy term in the background refractive index. From our modeling we obtain a Rabi splitting of 360 meV, which is in agreement with values reported in literature. [1, 5, 6, 32]

Although the Cauchy-Lorentz dielectric model in **Equation 4** provides an accurate electromagnetic description of the observed polaritonic dispersion, it incorporates light-matter interactions implicitly through the frequency-dependent susceptibility. To explicitly resolve the hybridization between the photonic cavity mode and the excitonic resonances, we introduce an effective Hamiltonian formalism.

We, therefore, consider a single exciton state $E_t$ coupled to the bare photonic branch described by the Cauchy dispersion. The resulting effective two-level Hamiltonian at each wavevector $\boldsymbol{k}$ is:

$$H(\boldsymbol{k}) = \begin{bmatrix} E_b(\boldsymbol{k}) & g \\ g & E_T \end{bmatrix}, \tag{5}$$

Where $E_b(\boldsymbol{k})$ is the energy of the bare photon (decoupled from the exciton) in the crystal, $g$ is the photon-exciton coupling strength and $E_T$ is the energy of the transverse exciton.

The term $E_b(\boldsymbol{k})$ is calculated by resolving the relation for the wavevector:

$$\boldsymbol{k} = \frac{E_b}{\hbar c} n_b(E_b(\boldsymbol{k})), \tag{6}$$

Where $n_b$ is the Cauchy component of the dielectric permittivity of the microcrystal, and we obtain $E_b(\boldsymbol{k})$ as:

$$E_b(\boldsymbol{k}) = \frac{\hbar c \boldsymbol{k}}{n_b(E_b(\boldsymbol{k}))}, \tag{7}$$

**Equation 7** is an implicit equation since $n_b$ directly depends on $E_b$. We can, however, recognize it as the dispersion relation obtained by solving Helmholtz equation in the wavevector domain (see **Section 4 of the SI)**. As such, it represents the energy of the electromagnetic eigenmode in the dielectric background. Even though in this form it is not possible to derive an analytical solution, the following expression can be solved numerically:

$$E_b(\boldsymbol{k})n_b(E_b) = \hbar c\boldsymbol{k}. \tag{8}$$

The value of $g$ in the Hamiltonian of **Equation 5** can be directly calculated from **Equation 4**, starting from the dispersion equation:

$$k^2 = \frac{E^2}{(\hbar c)^2}\left[n_b^2(E) + \frac{\xi(E_L^2 - E_T^2)}{E_T^2 - E^2}\right] \tag{9}$$

To comply with the Hermitian nature of the Hamiltonian, in **Equation 9** we neglect the term $\Gamma$ present in **Equation 4**. From **Equation 9,** an approximated expression for $g$ can be found (see **Section 5** of the SI):

$$g = \frac{1}{2}\left(\frac{\xi(E_L^2 - E_T^2)}{n_b(E_t)n_g(E_T)}\right)^{1/2}, \tag{10}$$

Where $n_g$ is the group index derived from a Taylor expansion around the zero detuning point $E_b(k_0) = E_T$ so that $n_g(E) = n_b(E) + E\,(dn_b/dE)$. **Equation 10** provides a value of g = 179.6 meV, thus resulting in a Rabi Splitting equal to 359.2 meV, in excellent agreement with the value found by inspecting the dispersion of **Figure 3D** (360 meV).

Diagonalization of the Hamiltonian in **Equation 5** yields two polariton eigenvalues $E_{\mathrm{LP}(0)}(\boldsymbol{k})$ and $E_{\mathrm{UP}(0)}(\boldsymbol{k})$. The resulting dispersions are shown in **Figure 3D** as the blue and red dashed lines (see also **Figure S6** for Hopfield coefficients**)**, together with the uncoupled Cauchy cavity photon branch (blue dashed line) and the exciton energy $E_T$ (gray dashed line). **Figure 3D** also shows that the two eigenvalues of the Hamiltonian in **Equation 5** correspond to the two branches of the real dielectric dispersion of the microcrystal. This establishes a direct connection between the real part of the total dielectric permittivity and the real eigenvalues obtained through the approach of **Equation 5**. The full discussion of this Jaynes-Cummings Hamiltonian approach is presented in **Section 6 of the SI**.

Although the exciton-photon coupling discussed so far elucidates the excitonic stop band at energies above the main PL emission peak in **Figure 3A,C**, and describes the general features of the strong light-matter interaction, it fails to reproduce details such as the sharp dips in reflectance that occur just above the Reststrahlenband (for example at 2.387 eV in Figure 3C). For more precise modeling of the exciton-cavity coupling we therefore need to introduce additional excitonic levels.

Starting from **Eq. (4)**, we introduce additional excitonic oscillators and use a Franck-Condon-inspired weighting of the linewidths $\Gamma_n$ as described in detail in the **SI in Section 7**. Such an approach leads to a modular permittivity that we can express as:

$$\varepsilon_{\text{tot}}(E) = \varepsilon_b\big(\lambda(E)\big) + \varepsilon_{\text{ex}}(E) + \sum_j \varsigma_j \frac{\xi(E_{L,j}^2 - E_{T,j}^2)}{E_{T,j}^2 - E^2 + i\Gamma E}, \tag{11}$$

The third term represents the additional excitonic states where $\varsigma_j$ is the Franck-Condon-like weight and $j$ indicates the *j-th* added exciton level.

We note that such modeling does not specify the physical nature of these excitonic oscillators. Plausible origins of these additional excitonic levels could stem from the exciton fine structure at the band edge (as was considered in ref. [6]), or from phonon-assisted transitions of the band edge excitons. [38] We argue that these additional exciton levels originate from a phonon-dressed replica of the fundamental exciton with energies that we can derive from our resonant Raman spectroscopy experiments (**Figure S7A**). This assignment, which motivates the extension to a three-level exciton-photon Hamiltonian, is supported by the following experimental and theoretical considerations. We observe a shift of both the Reststrahlenband edge and of the sharp dips with respect to orthogonal linear in-plane polarization of the light, as shown in **Figure S7B-C.** Since the fine structure of band edge excitons reveals an energy difference of about 3 meV with respect to the x- and y-directions of the octahedral lattice, [37] this shift can be attributed to the energy difference in the exciton levels for the two orthogonal polarisations that enters in Eq. (4). The fact that the sharp dips follow the shift of the band edge indicates that the additional exciton oscillator should be coupled to the first, which is the case for phonon assisted transitions. Furthermore, we note that the phonon energy needs to be sufficient to exceed the Reststrahlenband (to be above ca 30 meV), since the latter is damping the transitions. Considering the sequence of peaks that we observe in the resonant Raman spectrum in Figure S7A, we think that the picture of a polaronic progression[20] is the most fitting interpretation.

Therefore, we consider phonon-assisted transitions of the band edge excitons to define the energies of the additional oscillators, and we extract the phonon energy of 37 meV from our resonant Raman spectroscopy experiments (**Figure S7**) and the shift of the PL peak replicas (**Figure S2**). With these three exciton levels (illustrated in **Figure 4A**), we are able to accurately model the energetic position of the dip in reflectance at 2.39 eV, as shown in **Figure 4B**.

The presence of an additional phonon-dressed excitonic level results in a $3 \times 3$ Hamiltonian:

$$H(\boldsymbol{k}) = \begin{bmatrix} E_b(\boldsymbol{k}) & g_0 & g_1 \\ g_0 & E_t & 0 \\ g_1 & 0 & E_t + \Omega_1 \end{bmatrix}, \tag{12}$$

Where $E_b(\boldsymbol{k})$ is the photonic background dispersion, $E_t$ is the fundamental transverse exciton energy, and $\Omega_1$ represents the energy separation between the fundamental exciton ($X_0$) and its phonon-dressed replica ($X_1$). The parameters ($g_0$) and ($g_1$) describe the coupling strengths of the photonic background to the fundamental exciton and its phonon replica, respectively. We neglect direct coupling between the two excitonic resonances and express the vectorial basis as:

$$\psi = \begin{pmatrix} C \\ X_0 \\ X_1 \end{pmatrix}, \tag{13}$$

The related eigenvalues are obtained by solving:

$$H(\boldsymbol{k})\,\psi_n(\boldsymbol{k}) = E_n(\boldsymbol{k})\,\psi_n(\boldsymbol{k}). \tag{14}$$

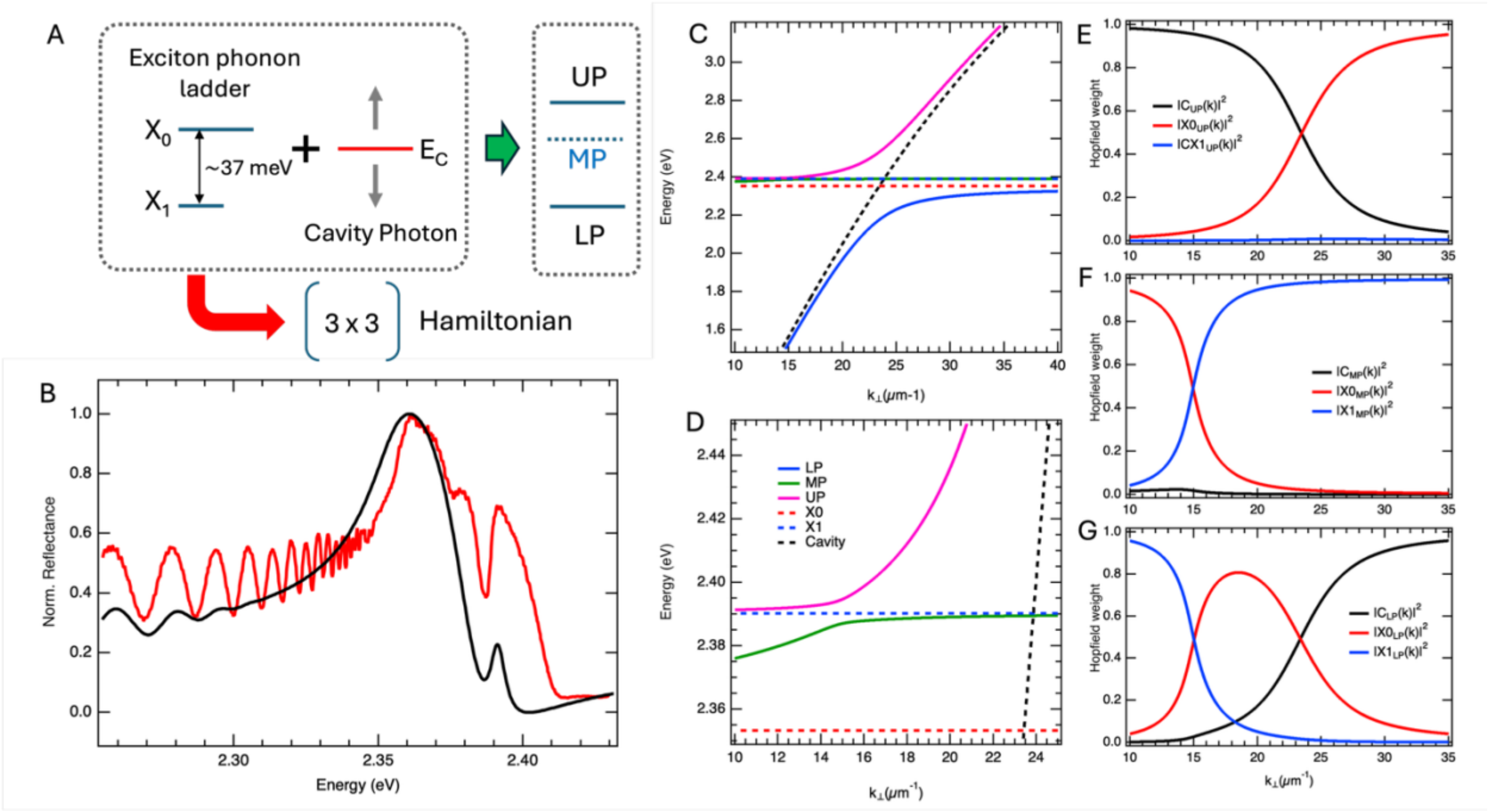

**Figure 4. Strong coupling considering multiple excitonic levels.** A) Illustration of the phonon assisted exciton states that lead to coupling of multiple exciton levels with the cavity photons, resulting in upper (UP), middle (MP) and lower (LP) polariton states. B) Simulated (black) and experimental reflectance spectrum of the 2.5 µm thick microcrystal. With the additional oscillators also the two dips in the excitonic stop band can be reproduced. C) Rabi splitting calculated by the Jaynes-Cummings Hamiltonian approach including an excitonic replica shifted by 37 meV with respect to the band edge exciton, resulting in upper, lower and middle polariton branches. D) Magnified plot of the band edge range where the middle polariton branch can be clearly distinguished. Interestingly, the splitting of the middle polariton branch (green) with the UP (magenta) is in between 8-50 meV for $\boldsymbol{k} < 20\ \mu m^{-1}$, which corresponds to the range in which we measured the phonon energies by resonant Raman spectroscopy. E-G) Hopfield coefficients calculated for the three polariton branches, evidencing that the LP (E) and UP (G) modes have photonic and excitonic contributions, while the middle polariton (F) is mainly excitonic.

The dispersion derived with the $3 \times 3$ Hamiltonian is plotted in **Figure 4C-D**. In addition to the upper and lower polariton branches we obtain a middle polariton (green solid line). To provide a more detailed view of the evolution of the additional polaritonic branch, in **Figure 4D** we focus on the energy range near the excitonic levels. An additional anti-crossing manifests, where the energy of the X1 replica ($E_T + \Omega_1$, dashed blue horizontal line in **Figure 4D**) constitutes the horizontal asymptote. The Hopfield coefficient analysis reveals that the LP branch (**Figure 4E**) is dominated by the interaction between the cavity and the band edge exciton X0, and that it gradually switches from a mainly photonic behaviour to an excitonic one. The middle polariton (**Figure 4F**) has mainly excitonic character, gradually switching from an almost purely X0 flavor to a “phonon-dressed” X1 character. The upper polariton (**Figure 4G**) switches from a “phonon-dressed” character to a mainly photonic behavior, passing through a markedly purely excitonic flavor.

We now focus on the anticrossing between the UP and MP branches that is evident in Figure 4D at around 14.5 $\mu m^{-1}$. The Hopfield coefficients in Figure 4E-G already reveal that the underlying polaritonic eigenstates retain a finite photonic contribution. However, this anticrossing occurs at significantly smaller wave vector than avoided crossing of the cavity mode with the exciton levels (Figure 4C). To illustrate the photonic contribution to the anticrossing between the UP and MP branches at 14.5 $\mu m^{-1}$, we present a reduced Hamiltonian modeling approach that focuses on this interaction, and neglects coupling with the LP that at such small wave vectors is strongly detuned. To this end, we reformulate the 2 x 2 Hamiltonian formalism discussed before (see Figure 3D) by substituting the cavity mode ($E_b(\boldsymbol{k})$) with the resulting UP branch, and the exciton $E_T$ with the replica X1. This means that the interaction between the photonic background and the phonon-dressed excitonic replica $X_1$, originally described in the 3 x 3 Hamiltonian by the coupling coefficient $g_1$, can equivalently be expressed in terms of the photonic amplitudes of the polaritons. Such projection yields an effective coupling coefficient $G_1(\boldsymbol{k}) = g_1 C^{UP(0)}(\boldsymbol{k})$, where $C^{UP(0)}$ represents the photonic amplitude of the upper polariton eigenstate of the original 2 x 2 Hamiltonian. Therefore, the effective coupling between UP(0) and X1 emerges directly from the original interaction between the photonic background and the phonon-dressed excitonic replica, weighted by the photonic amplitude of UP(0).

We note that this Hamiltonian modeling can be readily generalized to an arbitrary number N of phonon-dressed excitonic replicas, each characterized by an energy $E_T + \Omega_j$ and an effective coupling $G_j(k)$, as discussed in **Section 7 of the SI**. Therefore, in principle, the appearance of additional dips can be modeled with additional excitonic levels, i.e. by introducing more exciton replicas (**see Figures S8-S10**). However, we propose a different origin for additional mode splitting that we observed in our measurements.

The reduced $2 \times 2$ Hamiltonian describing the interaction of the unperturbed UP(0) with the exciton replica X1 can be expressed as:

$$H(\boldsymbol{k}) = \begin{bmatrix} E^{0}_{UP(0)}(\boldsymbol{k}) & G_1(\boldsymbol{k}) \\ G_1(\boldsymbol{k}) & E_{X_1} \end{bmatrix}, \tag{15}$$

In this reduced representation, the diagonal elements are the unperturbed upper polariton energy $E_{UP(0)}$ (**k**) and the phonon-dressed exciton energy $E_{X1} = E_T + \Omega_1$, while the off-diagonal elements are both given by $G_1(\mathbf{k})$.

**Figure 5A** shows the polaritonic branches obtained from the reduced 2 × 2 model, evidencing their agreement with the full 3 x 3 Hamiltonian solution. However, the dispersions in Figure 5A nicely demonstrate that the secondary avoided crossing at 14.5 $\mu m^{-1}$ between the UP and MP of can be understood as the interaction between the unperturbed upper polariton UP(0) and the exciton replica X1. This has important implications for the photonic and phonon-dressed excitonic components involved in the polaritonic light-matter interaction, because the UP(0) mode has inherent photonic character (evidenced by the Hopfield coefficient analysis in **Figure 5B**). The hybridization involving photonic, excitonic and phononic contributions is evidenced by the Hopfield weights of the reduced Hamiltonian (**Figures 5B)**. The lower-energy branch evolves from a predominantly exciton-polariton UP(0) character to a predominantly phonon-dressed exciton ($X_1$) character, while the upper-energy branch exhibits complementary evolution. These results demonstrate that the additional avoided crossing can be understood, within our effective Hamiltonian description, as the interaction of an exciton-photon polariton with a phonon-dressed excitonic resonance (Figure 5A and **Figure S11**).

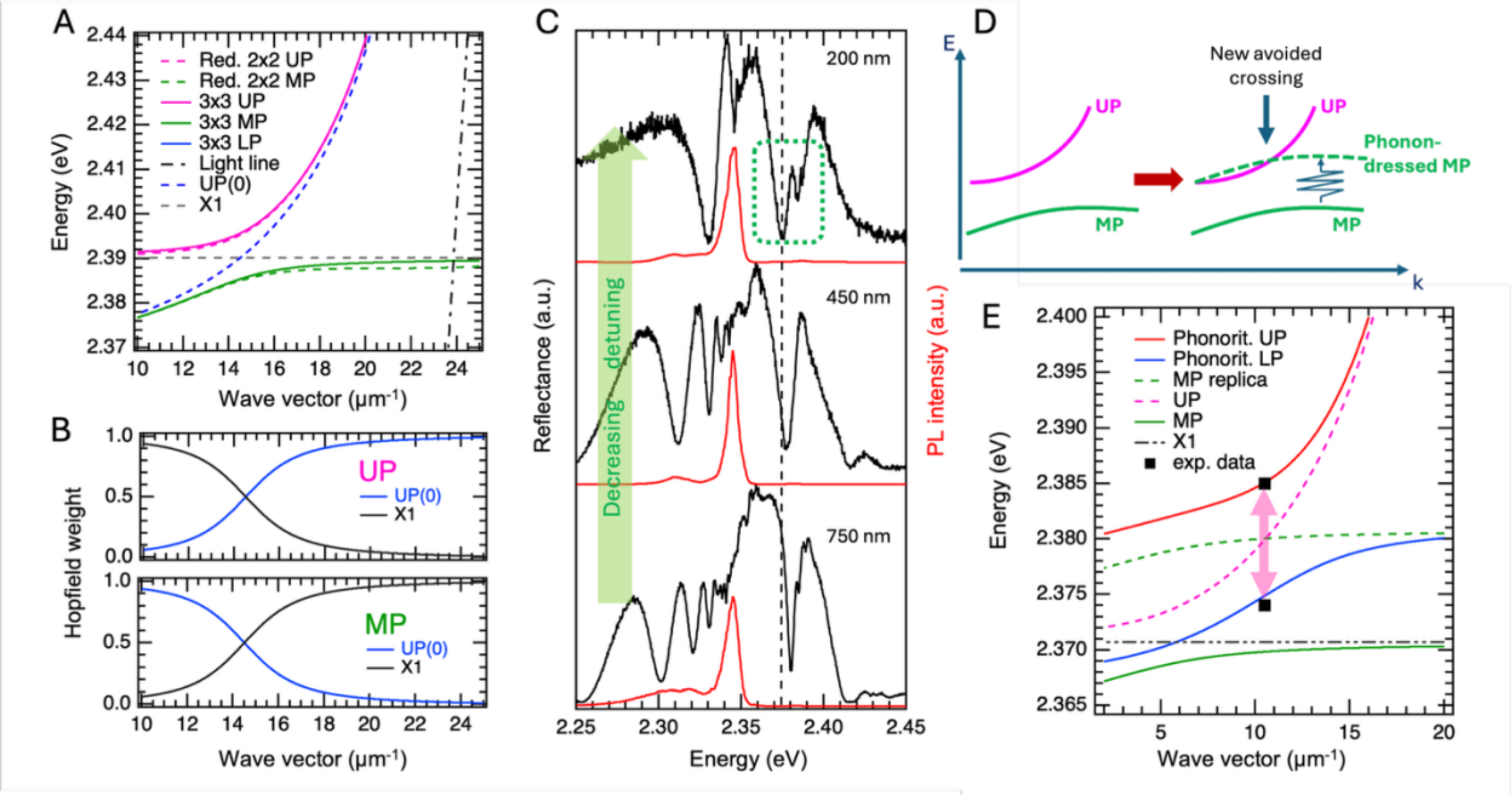

**Figure 5. Secondary Rabi and phonoriton splitting.** A) Comparison between the polaritonic dispersion obtained from the full $3 \times 3$ Hamiltonian (solid lines) and the reduced $2 \times 2$ Hamiltonian (dashed lines), describing the effective interaction between the unperturbed upper polariton UP(0) (blue dotted line) and the phonon-dressed excitonic replica $X_1$ (green line). The grey horizontal line shows the energy of X1. The reduced 2 x 2 model closely reproduces the middle (MP) and upper (UP) polariton branches of the full 3 x 3 Hamiltonian. B) Hopfield weights of the lower-energy (MP) and higher-energy (UP) eigenstates of the reduced Hamiltonian, respectively, showing the wavevector-dependent contributions of the unperturbed upper polariton (blue) and the phonon-dressed excitonic replica (black). C) Reflectance and PL spectra from three crystals with different thickness that show different detuning of the cavity mode with the exciton levels. For the thinnest (200 nm) crystal a strong Fano-like feature is present in the reflectance at the energy of just below the PL peak. The single reflectance dip that is present at around 2.38 eV in the 750 and 450 nm thick crystals shows a clear splitting in the spectrum of the 200 nm thick crystal (highlighted by the green dashed rectangle. The peak splitting marked in the green rectangle is ~10 meV. AFM data of the microcrystals is shown in **Figure S12,** and **Figure S13** reports spectra from more microcrystals. D) Scheme illustrating the phonon-dressed MP. E) Polariton dispersion including an additional phonon-dressed polariton (green dashed line) with respect to A). The phonon-dressed MP that is shifted by 10.3 meV with respect to the MP (green line) leads to a crossing with the UP (dashed magenta line) of the full 3 x 3 Hamiltonian. The result is the avoided crossing of the blue and red dispersions that are the solutions of the reduced 2 x 2 phonoriton Hamiltonian.

**Figure 5 C** shows reflectance spectra from 2D PEPI microcrystals with submicron thickness. The evolution of the fundamental Fabry-Pérot cavity mode into a Fano line shape[41] with decreasing microcrystal thickness evidences the tuning of the cavity mode with the band edge exciton energy. For 750 nm and 450 nm thickness the Fabry-Pérot oscillation of the microcrystal cavity can still be discerned, and consistent with the decreasing thickness the number of oscillations decreases. For 200 nm microcrystal thickness, we find only a single minimum in reflectance below the band edge (i.e. on the left of the main PL peak) that features a prominent Fano line shape, evidencing a strong resonance of the 2D photonic microcrystal slab with the band edge exciton levels. Focusing on the reflectance around 2.38 eV, we see a single dip for 750 nm and 450 nm thick microcrystals that red shifts with deceasing thickness, and the emergence of a distinct double-dip feature for 200 nm thickness (highlighted by the dashed green rectangle). We propose that this double dip results from an additional anticrossing of the UP with a phonon-dressed MP as illustrated in **Figure 5D**. Extending the concept of the reduced Hamiltonian, we can construct a “phonoriton” 2 x 2 Hamiltonian that considers the interaction of the UP and the $MP_{ph}=MP + \Omega_{ph}$ (see **Section S9** in the SI for more details.) Here $\Omega_{ph}$ is the energy of the lowest optical phonon mode of the 2D PEPI microcrystals in Figure S7A (10.3 meV), leading to good agreement with our experimentally observed splitting (**Figure 5E**). We note that 10.3 meV corresponds to the UP-MP splitting calculated for the microcrystal of 200 nm thickness (**Figure S14**), and that the MP is closer to the upper Reststrahlenband edge, consequently lower phonon energies are sufficient to exceed the Reststrahlenband. This shines more light on the involvement of the phonon modes in the phonoriton interaction. Following the polaron progression model of ref. [20], we can conclude that the higher energy exciton replicas observed in reflectance and PL stem from interaction with the vibronic modes at low energy of few meV. The Reststrahlenband is attenuating the transitions with the lower resonances of the progression series, however, for decreasing microcrystal thickness the width of the Reststrahlenband decreases significantly (Figure S15B), [6, 7] which allows lower frequency resonances to come into play. Therefore, for the 200 nm thick microcrystal $X1= E_T +17.4$ meV, thus the phonon energy corresponds to the $3^{rd}$ peak of the progression (Figure S7A). In Figure 5E we show the MP branch (green line) and its phonon-shifted replica (green dashed line). The phonon-shifted MP replica features a crossing with the UP (dashed magenta line), that leads to an avoided crossing (red and blue lines) by introducing a coupling term in the reduced 2 x 2 phonoriton Hamiltonian. We therefore attribute the observed

resonance splitting around 2.38 eV to strong light-matter interaction that directly involves excitons, photons and phonons, facilitated by the splitting of the UP and MP that corresponds to the energy of optical phonons of the 2D PEPI microcrystals.

Summarizing our findings, we arrive at the following scenario: the 2D PEPI photonic microcrystal slabs sustain diverse light–matter interactions involving photonic branches, excitons and phonons, and give rise to polaritons involving phonon-dressed excitons and to phonoritons through further hybridization of polaritonic states. In detail, we identify a primary Rabi splitting (360 meV) between the UP(0) and LP(0) branches at 23.4 $\mu m^{-1}$, originating from the interaction of the band-edge exciton with the photonic branch. Additional spectral features can be related to additional excitonic resonances that we consider as phonon replicas. Then, we find a secondary Rabi splitting with a minimum energy separation of approximately 10 meV at 10.5 $\mu m^{-1}$, originating from the interaction between a polariton, the UP(0) mode, and the phonon-dressed excitonic replica X1. This coupling generates the UP and MP branches. Finally, we describe a ternary splitting of a 9 meV arising from the coupling between the UP and the phonon-dressed MP, favoured by the matching of the UP–MP splitting with the phonon energy. Such phonoriton generation can only occur under the resonant condition when the polariton splitting matches the phonon energy.

## Conclusion

We presented a detailed discussion of the strong light matter interaction in 2D perovskite microcrystals that act as self-hybridized cavities, sustaining various polariton modes. Exciton-photon coupling can account for the emergence of an excitonic stop band, but to analyse the appearance of well-defined dips in reflectance at the band edge, additional coupling to phonon-dressed exciton and polariton states needs to be considered. With a Hamiltonian modeling approach, we reveal the intricate three-particle interaction in the polaritonic response, involving photons, exciton and phonons, and provide detailed insights in the mode coupling. In particular, under the condition that the polariton splitting matches the energy of the phonons, we observe an additional mode splitting that can be attributed to phonoritons. This first observation of phonoriton coupling in a single material cavity system provides exciting new opportunities in strong light-matter coupling that potentially enable to tailor the polaritonic response in the visible spectral range through manipulation of the vibrational properties of the microcrystals, for example by pressure, strain, polarization directionality, or specific design of the organic layers.

## **Supporting Information**.

A PDF document with the following content is available free of charge

- Section 1. Experimental methods, and optical properties of the 2D perovskite microcrystals.
- Section 2. Refractive index modelling
- Section 3. Validation of the momentum-space dispersion from the reconstructed refractive index
- Section 4. Derivation of the implicit equation for $E_b(k)$
- Section 5. Derivation of the exciton-photon coupling from the Lorentz oscillator strength
- Section 6. Cauchy-Background-Exciton Jaynes-Cummings Model
- Section 7. Jaynes Cummings Hamiltonian incorporating additional phononic modes
- Section 8. Phonon-Dressed Polaritonic States
- Section 9. Construction of the phonoritonic Hamiltonian and mapping of the coupling-induced dispersion
-

## Corresponding Author

*vincenzo.caligiuri@unical.it; linmiaoling@semi.ac.cn; roman.krahne@iit.it

## Author Contributions

The manuscript was written through contributions of all authors. All authors have given approval to the final version of the manuscript. ‡These authors contributed equally.

## Funding Sources

European Union's Horizon Europe programme (Marie Skłodowska-Curie project DELIGHT No. 101131111

## ACKNOWLEDGMENT

R.K. and A.S. acknowledges funding from Horizon Europe through the MSCA Project 101131111 – DELIGHT.

**Supporting Information for**

# Phonon-dressed polaritons in self-hybridized 2D lead-halide perovskite microcrystal cavities

*Vincenzo Caligiuri, Lin-Han Li, Jin-Yang Lou, Martina Borreani, Alexander Schleusener, Sudhir K. Saini, Miao-Ling Lin, Ping-Heng Tan and Roman Krahne*

## Section 1. Experimental methods, and optical properties of the 2D perovskite microcrystals.

Powders were prepared following a previously reported method with slight modifications. [1] Briefly, $PbI_2$ (0.25 mmol) was dissolved in a mixture of HI (200 µL) and $H_3PO_2$ (108 µL), the latter added to reduce the $I_2$ formed by oxidation of HI, and ethyl acetate (2 mL) was then added. PEA (0.6 mmol) was injected into the solution, and the $PEA_2PbI_4$ powder precipitated immediately. The mixture was stirred for at least 3 h to complete the reaction. The powder was recovered by centrifugation at 6000 rpm for 2 min, redispersed in ethyl acetate (2 mL) and washed twice more in the same way. The purified powder was dried under vacuum for 1 h.

Growth of 2DLP MC on Substrates. The solutions were prepared and the microcrystals were grown in a $N_2$-filled glovebox. $PEA_2PbI_4$ powder (0.0105 mm) was dissolved in ACN (1 mL), and 100 µL of this solution was diluted with 900 µL of ACN. Toluene (2.5 mL) was then added as an antisolvent to bring the solution close to saturation. A 5 µL drop of the resulting solution was dropped onto a 0.5 × 0.5 $cm^2$ glass substrate Chemicals. Lead(II) iodide ($PbI_2$, 99%), hydroiodic acid (HI, 57 wt% in $H_2O$, distilled, 99.999% trace metals basis), hypophosphorous acid ($H_3PO_2$, 50 wt% in $H_2O$), phenethylamine (PEA, 99%), ethyl acetate (≥99.5%), toluene (anhydrous, ≥99.7%) and acetonitrile (ACN, anhydrous, 99.8%) were purchased from Sigma-Aldrich and used without further purification.

Powder Synthesis. $PEA_2PbI_4$ patterned with gold markers, which was placed in a covered Petri dish (3 cm in diameter) at room temperature to slow down solvent evaporation.

X-Ray Diffraction. The microcrystalline powders were pressed on a glass slide and placed on a zero-diffraction silicon substrate for the measurements. XRD patterns were recorded under ambient conditions using a parallel beam geometry and in symmetric reflection mode with a PANalytical Empyrean X-ray diffractometer with a 1.8 kW CuKα ceramic X-ray tube and a PIXcel3D 2×2 area detector, operating at 45 kV and 40 mA.

Optical Characterization at Room Temperature. Photoluminescence (PL) spectra were recorded using an Edinburgh Instruments FLS920 fluorescence spectrometer, which is equipped with a Xenon lamp and monochromator for steady-state excitation. Time-resolved PL was measured using a time-correlated single-photon counting (TCSPC) unit in combination with a pulsed diode laser. Samples were excited at 372 nm with 50-ps pulses at a 2-µs repetition rate. Confocal PL images were acquired using a Nikon A1R+/A1+ confocal laser scanning microscope, equipped with either a 20× air objective (NA 0.6) or a 60× oil immersion objective. Excitation was provided by a 400 nm laser, and PL was collected between 415 nm and 600 nm with a spectral resolution of 6 nm. Optical microscopy images were acquired with an optical profilometer Zeta-20 with 50x objective.

Micro PL, reflectance and Raman spectroscopy experiments at cryogenic temperatures. Photoluminescence (PL) measurements were performed using a 442 nm He–Cd laser at an excitation power of 0.3 µW. The samples were cooled to 4 K in a closed-cycle cryostat (attoDRY800). PL spectra were collected in a backscattering geometry using a Jobin–Yvon HR800 micro-Raman system equipped with a 50× long-working-distance objective (NA = 0.82), a 600 lines/mm diffraction grating, and a charge-coupled device (CCD) detector. Reflectance spectra were acquired using the same setup, with a white-light source in place of the laser. Raman spectra were acquired using the same 442 nm He–Cd laser at an excitation power of 45 µW. A 2400 lines/mm diffraction grating was used, and the Raman spectral resolution was 0.52 $cm^{-1}$. Laser plasma lines were removed using volume Bragg grating bandpass filters (OptiGrate Corp.), and the Rayleigh line was suppressed using three BragGrate notch filters (OptiGrate Corp.). For polarization-resolved PL and reflectance measurements, a linear polarizer and a rotatable half-wave plate (HWP) were placed in the common optical path, with the HWP between the polarizer and the objective. The polarization directions of the incident and collected light were simultaneously rotated by the HWP while maintaining a parallel-polarization configuration.

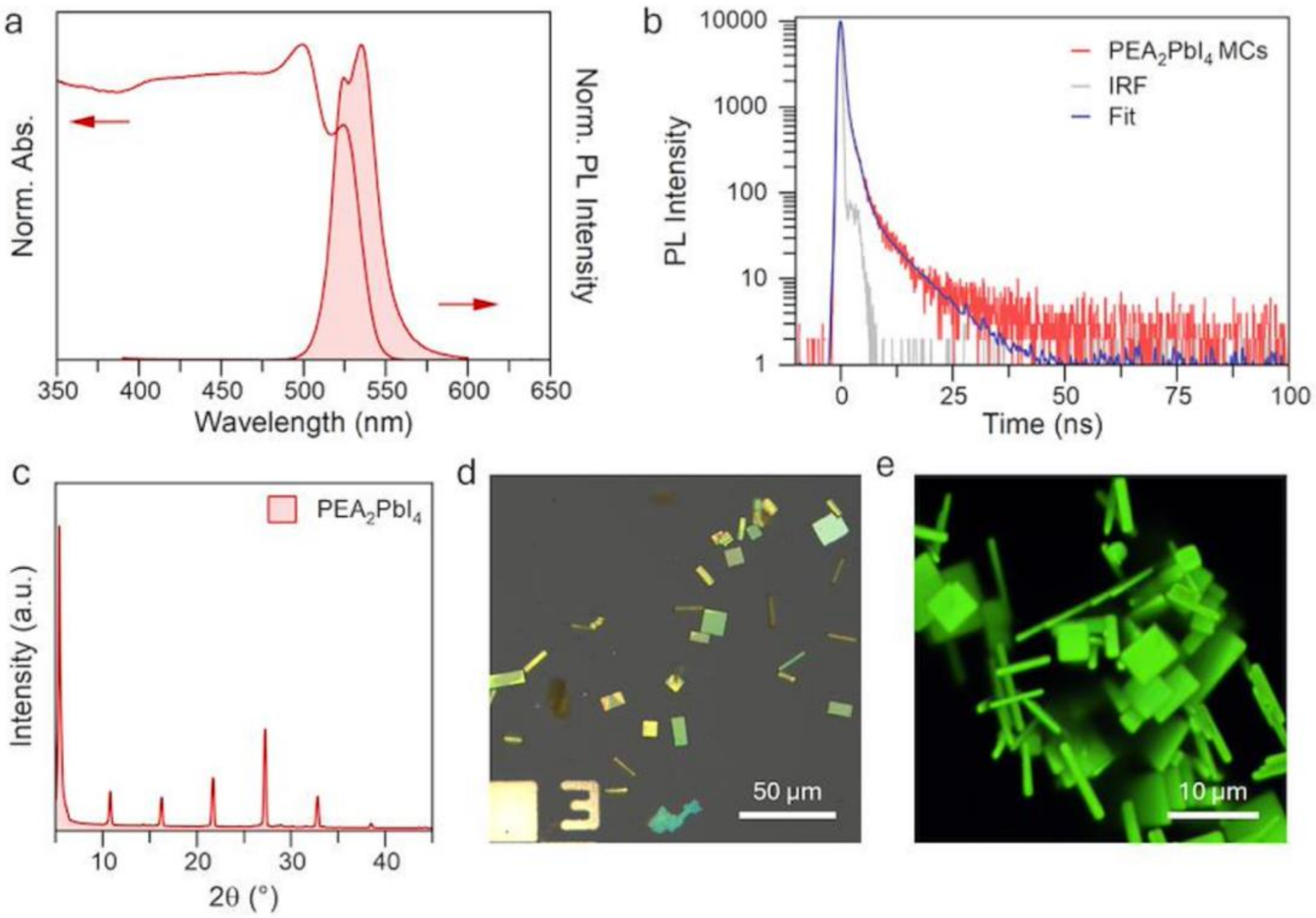

**Figure S1**. a) Absorption and emission spectra of the $PEA_2PbI_4$ microcrystal ensembles at room temperature. b) Time resolved photoluminescence decay. c) X-ray diffraction pattern showing the characteristic reflexes of the layered organic-inorganic structure. d-e) Optical microscopy and confocal fluorescence images of typical microcrystals on a Si substrate.

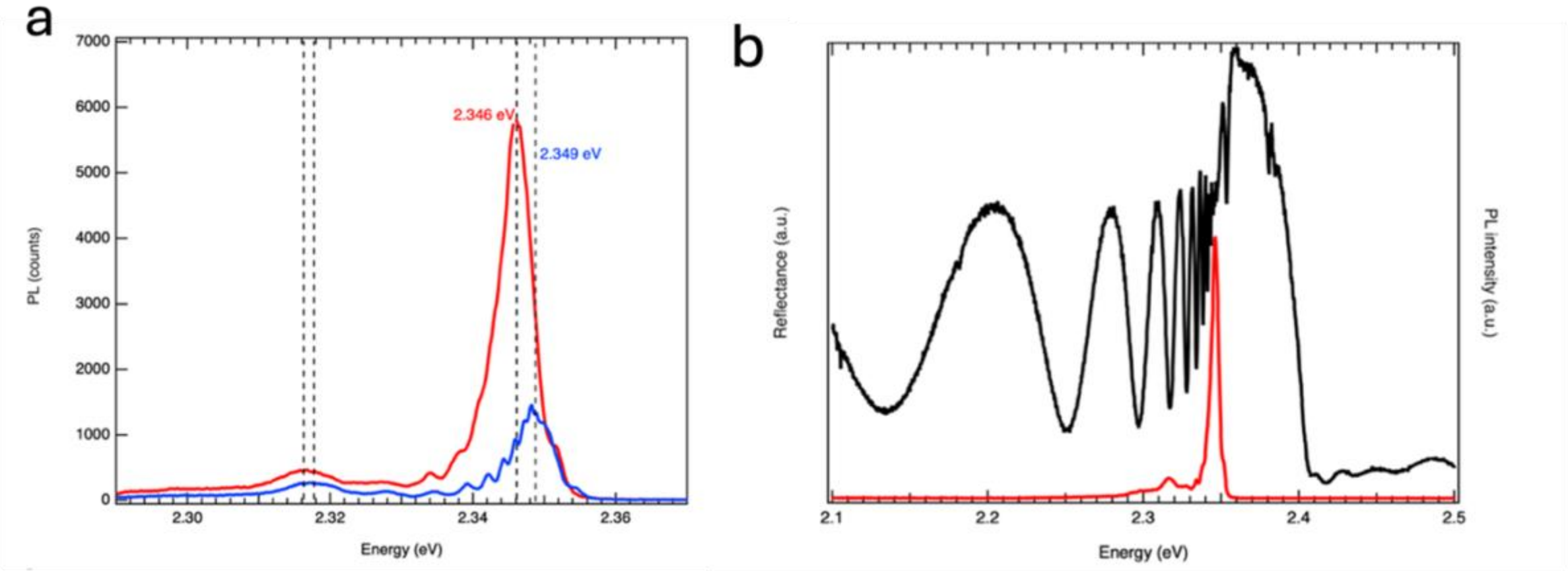

**Figure S2.** a) PL recorded from a microcrystal with 1 μm thickness along the two orthogonal in-plane directions of the edges. Laser excitation was at 442 nm and T = 4K. In the blue spectrum wiggles originating from the microcrystal slab cavity reflections are evident. A second weaker PL peak appears at 2.316 eV, thus 30 meV red-shifted from the main PL peak that can be assigned to a phonon replica. b) In-plane polarised reflectance plotted together with the corresponding PL spectrum.

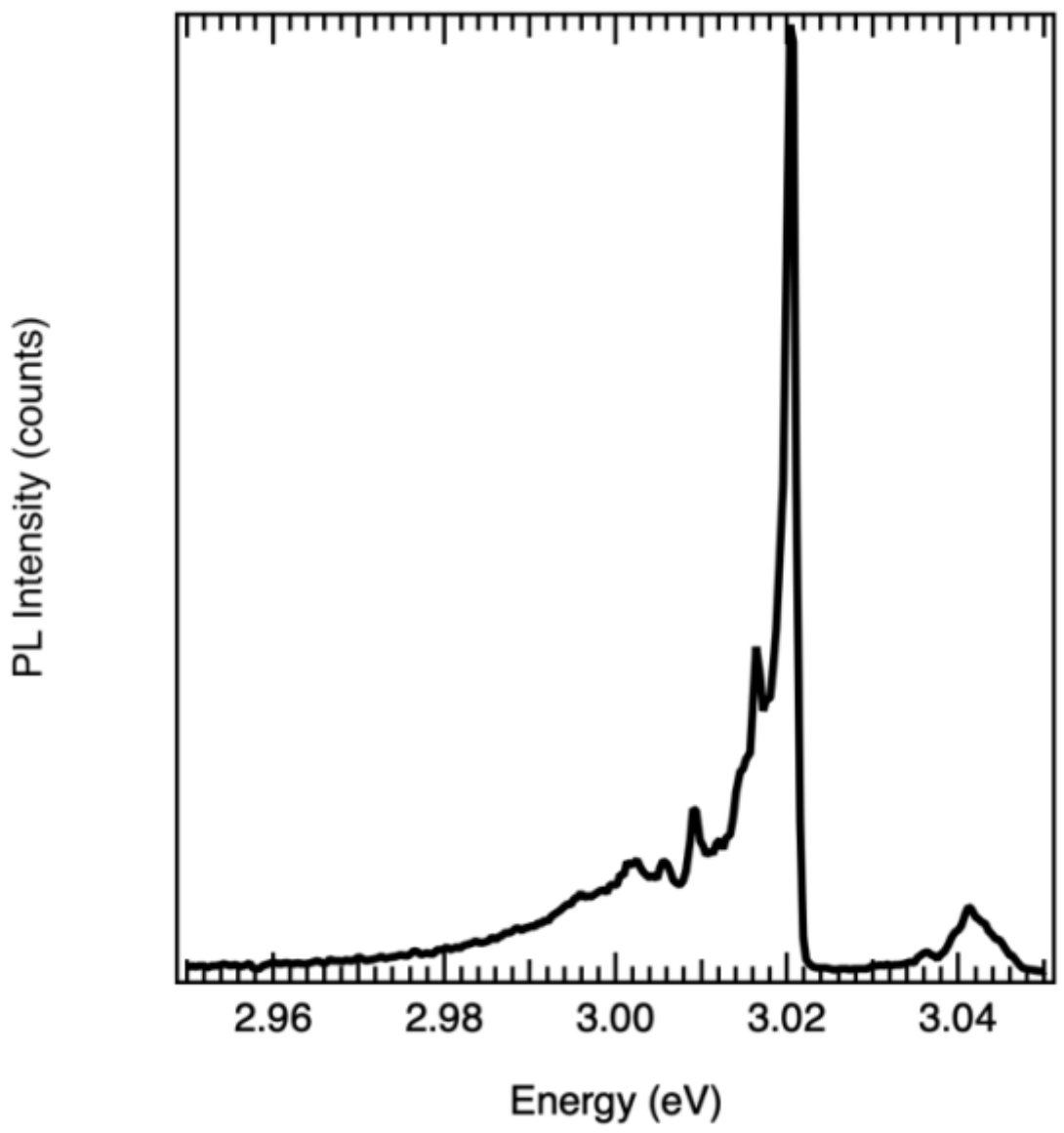

**Figure S3.** Photoluminescence from a $PEA_2PbBr_4$ microcrystal that features a clear intensity cutoff caused by the Reststrahlenband at 3.02 eV.

## Section 2. Refractive index modelling

The refractive index of single crystals was indirectly retrieved starting from the experimental reflectance spectra recorded from the 2.5 μm thick crystal, and applying the classic Fabry-Pérot condition to the reflectance minima. The reconstruction of the refractive-index dispersion starts from the identification of interference minima in the experimental reflectance spectrum. The measured reflectance $R(E)$, acquired as a function of photon energy $E$, is first restricted to the spectral window where the Fabry-Pérot modulation is clearly visible.

$$R_{\mathrm{osc}}(E) = R(E) - R_{\mathrm{bg}}(E),$$

We use the series of minima in Eq. (1) in the main text to derive the microcrystal thickness through an iterative fitting procedure by enforcing strict consecutiveness for the data set $\{\lambda_m, n(\lambda_m)\}$. As starting value, we take n=1.9 in the long wavelength limit (at 780 nm), [2] and we explore different combinations of lowest mode order $m_0$ and thickness *d*. From our global fitting we obtain d=2.5 µm and $m_0 = 13$.

The refractive-index dispersion reconstructed from Fabry-Pérot interference minima was analyzed using a structured multi-step fitting strategy in order to minimize parameter degeneracy and ensure physical robustness of the extracted quantities.

Here we adopted a sequential fitting pipeline:

*Exploratory fit:* all Cauchy and excitonic parameters $(A, B, C, g, \Gamma, E_T, E_L)$ were allowed to vary within reasonable bounds to identify parameter correlations and degeneracies.

*Background simplification*: the coefficient $B$ was found to be statistically indistinguishable from zero and strongly correlated with $A$ and $C$. It was therefore fixed to $B = 0$ without affecting the fit quality.

*Resonant decoupling:* a strong anti-correlation between $g$ and $E_L$ emerged in the fully free fit. The longitudinal exciton energy was therefore fixed to the value obtained in step (i), and the fit was repeated.

*Final constrained fit:* the transverse exciton energy $E_T$ was subsequently fixed to its optimized value, leaving $(A, C, g, \Gamma)$ as the only free parameters. This procedure stabilizes the oscillator strength and damping extraction without degrading the goodness of fit.

All fits were performed by nonlinear least-squares minimization against the reconstructed dataset $\{\lambda_m, n(\lambda_m)\}$ for $\lambda \geq 490$ nm, corresponding to the spectral region where the interference-based reconstruction is most reliable.

The final parameter values obtained from the constrained fit are reported below, together with their $1\sigma$ uncertainties derived from the covariance matrix:

**Table 1**. Final fitted parameters from the constrained Cauchy–Lorentz model. Reported uncertainties correspond to one standard deviation:

| Parameter | Value |
| --- | --- |
| A | 1.8719 ± 0.0094 |
| C | $(7.115 \pm 1.395) \times 10^{-3}$ |
| g | 21.65 ± 0.28 |
| $\Gamma$ | $(1.6924 \pm 0.0271) \times 10^{-2}$ eV |
| $E_t$ (fixed in Step (iv)) | 2.3533 eV |
| $E_l$ (fixed in Step (iii)) | 2.3591 eV |
| B (fixed in Step (ii)) | 0 |

**Table S1**: Covariance matrix of the free parameters $(A, C, g, \Gamma)$:

| | **A** | **C** | **g** | **Γ** |
|---|---|---|---|---|
| **A** | $8.83 \times 10^{-5}$ | $-1.18 \times 10^{-5}$ | $1.33 \times 10^{-3}$ | $8.61 \times 10^{-7}$ |
| **C** | $-1.18 \times 10^{-5}$ | $1.95 \times 10^{-6}$ | $-3.07 \times 10^{-4}$ | $-2.14 \times 10^{-7}$ |
| **g** | $1.33 \times 10^{-3}$ | $-3.07 \times 10^{-4}$ | $8.09 \times 10^{-2}$ | $6.84 \times 10^{-5}$ |
| **Γ** | $8.61 \times 10^{-7}$ | $-2.14 \times 10^{-7}$ | $6.84 \times 10^{-5}$ | $7.36 \times 10^{-8}$ |

Covariance matrix.

**Table S3.** Corresponding correlation matrix.

| | **A** | **C** | **g** | **Γ** |
|---|---|---|---|---|
| **A** | 1 | −0.897 | 0.498 | 0.338 |
| **C** | −0.897 | 1 | −0.774 | −0.567 |
| **g** | 0.498 | −0.774 | 1 | 0.886 |
| **Γ** | 0.338 | −0.567 | 0.886 | 1 |

The strong correlation between $g$ and $\Gamma$ reflects the intrinsic coupling between oscillator strength and linewidth in the vicinity of the resonance, while the anti-correlation between $A$ and $C$ is characteristic of truncated Cauchy expansions over a limited spectral window. Importantly, once $E_T$ and $E_L$ are fixed, no pathological parameter degeneracy remains, and all uncertainties remain well bounded.

The resulting refractive-index dispersion is shown in Fig. 2E of the main text, where the discrete values reconstructed from Fabry-Pérot interference minima are compared with the continuous Cauchy-Lorentz model.

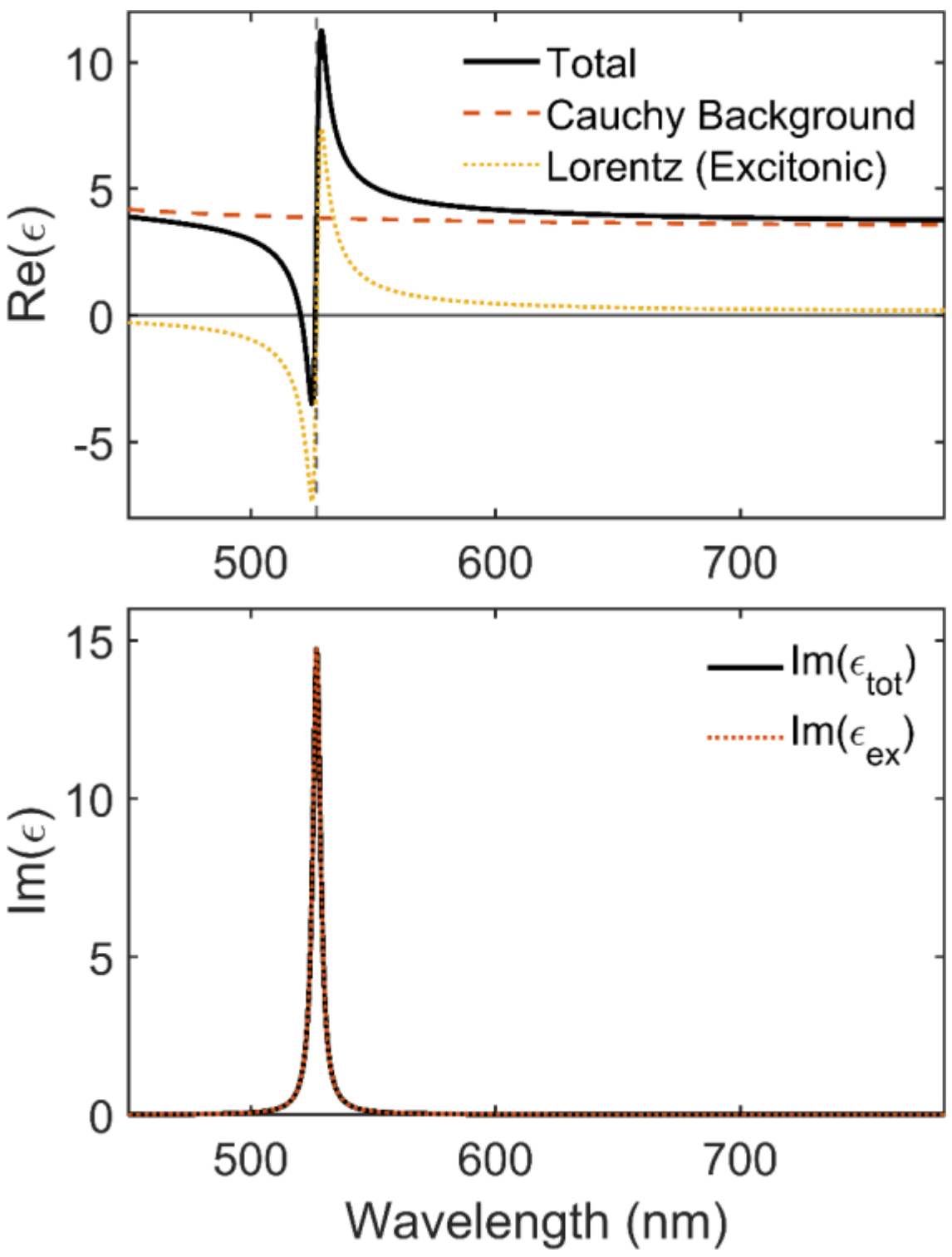

**Figure S4.** Real (top) and imaginary (bottom) parts of the complex dielectric function obtained from the final constrained Cauchy-Lorentz fit.

**Figure S4** displays the real and imaginary parts of the complex dielectric function obtained from the final constrained Cauchy-Lorentz fit. The total dielectric response (solid line) is decomposed into a smooth photon-like contribution, labeled *Cauchy Background*, and a resonant term associated with the excitonic transition, labeled *Lorentz (Excitonic)*.

Away from resonance, the dielectric function is dominated by the Cauchy background, which describes the slowly varying dispersive behavior of the medium. In the vicinity of the exciton energy, the Lorentz oscillator induces a characteristic dispersive distortion in $\mathrm{Re}(\varepsilon)$ and a sharp peak in $\mathrm{Im}(\varepsilon)$.

## Section 3. Validation of the momentum-space dispersion from the reconstructed refractive index

To independently validate the refractive-index dispersion extracted from the Lorentz/Cauchy parametrization, we performed scattering matrix method simulations (SMM) of the normal-incidence reflectance and compared them directly with the experimentally measured oscillatory reflectance component. The goal of this analysis is twofold: (i) to verify that the modeled dispersion accurately predicts the off-resonant Fabry-Pérot interference pattern, and (ii) to assess its predictive capability in the resonant spectral region associated with the Rabi splitting.

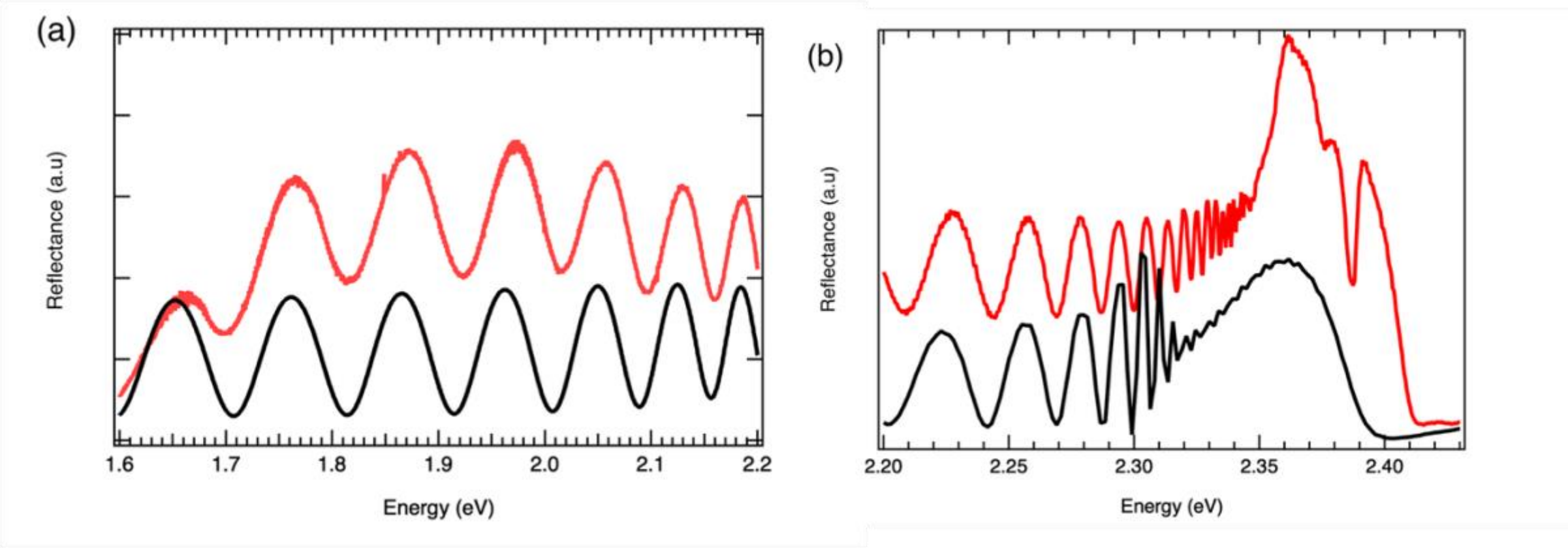

**Figure S5.** (a) Off-resonant reflectance oscillations (corresponding to 550-785 nm) comparing experiment (red) and SMM simulation (black, $t_d = 2.5\ \mu\mathrm{m}$) validating the Lorentz/Cauchy refractive-index model. The resonant spectral range is shown in Figure 3C. (b) Experimental (red) and finite-difference time-domain modeled (black) spectra (Lumerical) based on the extracted refractive index dispersion.

**Figure S5a** displays the comparison in the off-resonant window (550-785 nm), where absorption is weak and the reflectance is governed by thin-film interference. In this regime, the spectral phase of the oscillations provides a stringent test of the optical thickness $n(\lambda)d$. The positions of the interference minima were extracted from both experiment and simulation and quantitatively compared. We obtain a negligible systematic offset (mean signed error ME = 1.3 nm), demonstrating that the model correctly captures the overall optical phase. The mean absolute deviation is MAE = 7.9 nm, with a root-mean-square deviation RMSE = 9.7 nm and a standard deviation STD = 9.9 nm. The small bias and finite scatter are consistent with angular and spatial averaging inherent to the micro-reflectance geometry (finite numerical aperture and local thickness variations), which effectively broaden and slightly redistribute the interference extrema relative to the ideal normal-incidence SMM calculation. Importantly, the near-zero bias confirms that the Lorentz/Cauchy dispersion accurately reproduces the spectral coherence of the Fabry-Pérot oscillations in the off-resonant regime.

**Figure 5b** shows a zoom of the resonant window (510-550 nm), including the spectral region associated with the Rabi splitting. The same global normalization is used for both panels to preserve quantitative consistency. The SMM simulation reproduces the overall spectral evolution across the splitting region, confirming that the modeled complex refractive index captures the essential behavior. However, two localized discrepancies are visible. First, fine interference ripples appear slightly smoothed in the simulation compared to experiment. This effect is consistent with the strong correlation between the linewidth parameter $\Gamma$ and the oscillator strength $g$ found in the fitting procedure: modest variations of these parameters primarily affect ripple visibility through resonant loss without significantly altering the spectral phase. Second, an additional dip around 519 nm is observed experimentally but is not reproduced by the single-oscillator model. This feature likely reflects an additional physical contribution that is not included in the current minimal parametrization and will be discussed separately.

Overall, the SMM analysis demonstrates that the Lorentz/Cauchy refractive-index model provides an accurate and predictive description of the off-resonant optical response and reliably captures the spectral behavior across the Rabi splitting, with remaining localized discrepancies attributable to higher-order effects beyond the single-oscillator approximation.

## Section 4. Derivation of the implicit equation for $E_b(k)$

The photon-like branch entering the effective light-matter Hamiltonian is derived directly from electromagnetic wave propagation in the **non-resonant dielectric background** of the crystal. This background is described by the refractive index $n_b$, introduced through the Cauchy expansion, and by the corresponding relative permittivity $\varepsilon_b(\omega) = n_b^2(\omega)$. We consider a linear, homogeneous, isotropic, non-magnetic medium without free charges or currents, and assume a harmonic field dependence $e^{-i\omega t}$. The resonant excitonic contribution is excluded from $\varepsilon_b$, since it will be introduced separately through the light–matter coupling term.

Starting from the Helmholtz equation

$$\nabla^2 \mathbf{E}(\mathbf{r}, \omega) + \frac{\omega^2}{c^2} n_b^2(\omega) \mathbf{E}(\mathbf{r}, \omega) = 0. \tag{1}$$

We look for plane-wave solutions of the form

$$\mathbf{E}(\mathbf{r}, \omega) = \mathbf{E}_0(\omega)e^{i\mathbf{k}\cdot\mathbf{r}}, \qquad \mathbf{k} \cdot \mathbf{E}_0 = 0. \tag{2}$$

with

$$k^2 = \frac{\omega^2}{c^2} n_b^2(\omega). \tag{3}$$

The propagating branch therefore satisfies

$$k = \frac{\omega}{c}\, n_b(\omega). \tag{4}$$

Introducing the photon energy $E = \hbar\omega$ and using the *vacuum* wavelength $\lambda_0 = hc/E$ in the Cauchy expansion, the refractive index can equivalently be written as

$$n_b(E) \equiv n_b\left(\frac{hc}{E}\right) = A + B\left(\frac{E}{hc}\right)^2 + C\left(\frac{E}{hc}\right)^4. \tag{5}$$

We denote by $E_b(k)$ the energy of the uncoupled electromagnetic branch supported by this non-resonant dielectric background. The dispersion relation obtained from the Helmholtz equation then reads

$$E_b(k)\, n_b\big(E_b(k)\big) - \hbar c k = 0 \tag{6}$$

Equivalently,

$$E_b(k) = \frac{\hbar c k}{n_b\big(E_b(k)\big)} \tag{7}$$

Because the background refractive index depends on energy, this relation is implicit: at each prescribed wavevector $k$, $E_b(k)$ is obtained by numerically solving the scalar equation above. Substitution of the Cauchy expansion yields

$$AE_b + \frac{B}{(hc)^2}E_b^3 + \frac{C}{(hc)^4}E_b^5 - \hbar c k = 0, \qquad E_b = E_b(k) \tag{8}$$

In the constrained Cauchy fit employed here, $B = 0$, with $A = 1.8719$ and $C = 7.115 \times 10^{-3}\ \mu\mathrm{m}^4$ when the wavelength is expressed in $\mu\mathrm{m}$.

## Section 5. Derivation of the exciton-photon coupling from the Lorentz oscillator strength

The interaction between the non-resonant photonic background and the fundamental transverse exciton is described by the effective Hamiltonian:

$$H(k) = \begin{pmatrix} E_b(k) & g \\ g & E_T \end{pmatrix} \tag{9}$$

where ($E_b(k)$) is the uncoupled photonic energy, ($E_T$) is the transverse exciton energy, and (g) represents the exciton–photon coupling coefficient.

The eigenenergies of the coupled system are obtained by imposing the characteristic equation:

$$det[H(k) - EI] = 0 \tag{10}$$

which explicitly reads:

$$\begin{pmatrix} E_b(k) - E & g \\ g & E_T - E \end{pmatrix} = 0 \tag{11}$$

Evaluating the determinant gives:

$$(E_b(k) - E)(E_T - E) - g^2 = 0 \tag{12}$$

From which

$$\boxed{g^2 = (E_b(k) - E)(E_T - E)} \tag{13}$$

This expression provides the characteristic relation that must be reproduced by the electromagnetic dispersion equation to identify the coupling strength $g$ in terms of the parameters of the dielectric response. The complete electromagnetic dispersion equation can be directly retrieved from **Equation 4** of the main manuscript.

Starting from the general relation

$$k = \frac{2\pi}{\lambda} n(E) = \frac{E}{\hbar c} n(E) \tag{14}$$

For the permittivity and refractive index holds:

$$\varepsilon(E) = \varepsilon_b + \varepsilon_{ex}(E) \tag{15}$$

$$n(E) = \sqrt{\varepsilon(E)} \tag{16}$$

$$n(E)^2 = \varepsilon_b(E) + \varepsilon_{ex}(E) = n_b^2(E) + n_{ex}^2(E) \tag{17}$$

And therefore:

$$k^2 = \left(\frac{E}{\hbar c}\right)^2 \left[n_b^2(E) + n_{ex}^2(E)\right]; \tag{18}$$

$$(\hbar ck)^2 = E^2 n_b^2(E) + E^2 n_{ex}^2(E); \tag{19}$$

The wavevector $\boldsymbol{k}$ appearing in the left term can be expressed in terms of background energy $\mathrm{E_b}$ through the implicit non-linear equation for $E_b(\boldsymbol{k})$:

$$E_b(k) = \frac{\hbar ck}{n_b(E_b(k))}; \tag{20}$$

And therefore:

$$\hbar ck = E_b(k) n_b\big(E_b(k)\big); \tag{21}$$

We simplify the notation by omitting the dependence on $k$ from here on. Replacing in the previous expression for the wavevector:

$$E_b^2 n_b^2(E_b) = E^2 n_b^2(E) + E^2 n_{ex}^2(E) \tag{22}$$

we note here that the term $E_b^2 n_b^2(E_b)$ is non-linearly linked through the wavevector and cannot be simply decoupled. Explicating the excitonic term:

$$E_b^2 n_b^2(E_b) = E^2 n_b^2(E) + E^2 \xi \, \frac{E_L^2 - E_T^2}{E_T^2 - E^2}; \tag{23}$$

Or, equivalently:

$$\boxed{E_b^2 n_b^2(E_b) - E^2 n_b^2(E) = E^2 \xi \, \frac{E_L^2 - E_T^2}{E_T^2 - E^2};} \tag{24}$$

We now want to find a way to let the term $E_b - E$ appear, in order for the electromagnetic dispersion to be comparable with the characteristic equation of the interaction Hamiltonian. To do this, we recognize that the left term of the so obtained equation resembles the form of $f^2(E_b) - f^2(E)$ where $f^2(E_b) = E_b^2 n_b^2(E_b)$ and $f^2(E) = E^2 n_b^2(E)$. It is easy to imagine that, expanding $f(E)$ around $E_b$ could provide the term we are looking for, indeed:

$$f(E) \approx f(E_b) + f'(E_b)(E - E_b) \tag{25}$$

and, therefore:

$$f(E) - f(E_b) \approx f'(E_b)(E - E_b) \tag{26}$$

$$f(E_b) - f(E) \approx f'(E_b)(E_b - E) \tag{27}$$

considering $f^2(E_b) - f^2(E) = (f(E_b) - f(E)) \cdot (f(E_b) + f(E))$, we can write:

$$f^2(E_b) - f^2(E) \approx f'(E_b)(E_b - E) \cdot (f(E_b) + f(E)) \tag{28}$$

Since $f(E) = E n_b(E)$, we can calculate its derivative:

$$f'(E) = \frac{df(E)}{dE} = n_b(E) + E \frac{dn_b(E)}{dE}; \tag{29}$$

That coincides exactly to the definition of *group index* $n_g(E_b)$ and, therefore, applying the same conclusions to $f'(E_b)$ we have:

$$f'(E_b) = n_g(E_b) \tag{30}$$

And, as a consequence:

$$f^2(E_b) - f^2(E) \approx n_g(E_b)(E_b - E) \cdot (f(E_b) + f(E)) \tag{31}$$

That means:

$$E_b^2 n_b^2(E_b) - E^2 n_b^2(E) \approx n_g(E_b)(E_b - E) \cdot (E_b n_b(E_b) + E n_b(E)) \tag{32}$$

Recalling the complete dispersion equation:

$$E_b^2 n_b^2(E_b) - E^2 n_b^2(E) = E^2 \xi \, \frac{E_L^2 - E_T^2}{E_T^2 - E^2} \tag{33}$$

We can replace the approximated left term to obtain:

$$n_g(E_b)(E_b - E) \cdot (E_b n_b(E_b) + E n_b(E)) \approx E^2 \xi \, \frac{E_L^2 - E_T^2}{E_T^2 - E^2} \tag{34}$$

Now we recognize $E_T^2 - E^2 = (E_T - E)(E_T + E)$:

$$n_g(E_b)(E_b - E)(E_T - E) \cdot (E_b n_b(E_b) + E n_b(E)) \approx E^2 \xi \, \frac{E_L^2 - E_T^2}{(E_T + E)}; \tag{35}$$

And finally:

$$\boxed{(E_b - E)(E_T - E) \approx E^2 \xi \, \frac{E_L^2 - E_T^2}{n_g(E_b) \cdot (E_T + E)[E_b n_b(E_b) + E n_b(E)]}} \tag{36}$$

This expression can be directly compared to the characteristic equation of the Hamiltonian

$$g^2 = (E_b - E)(E_T - E) \tag{37}$$

and we obtain:

$$\boxed{g^2 \approx E^2 \xi \, \frac{E_L^2 - E_T^2}{n_g(E_b) \cdot (E_T + E)[E_b n_b(E_b) + E n_b(E)]}} \tag{38}$$

Since at the zero-detuning point $E_b \approx E \approx E_T$, we have:

$$E^2 \approx E_T^2 \tag{39}$$

$$E_T + E \approx 2E_T \tag{40}$$

$$E_b n_b(E_b) \approx 2E_T n_b(E_T) \tag{41}$$

$$n_g(E_b) \approx n_g(E_t) \tag{42}$$

And the equation for $g$ becomes:

$$\boxed{g \approx \frac{1}{2} \sqrt{\frac{\xi(E_L^2 - E_T^2)}{n_b(E_T) n_g(E_T)}}}; \tag{43}$$

The group index $n_g$ can be readily calculated recalling the Cauchy dispersion:

$$n_g = n_b(E) + E \frac{dn_b(E)}{dE} \tag{44}$$

Where

$$n_b(E) = A + B \left(\frac{E}{hc}\right)^2 + C \left(\frac{E}{hc}\right)^4 \tag{45}$$

It turns out that:

$$\frac{dn_b(E)}{dE} = \frac{2BE}{(hc)^2} + \frac{4CE^3}{(hc)^4} \tag{46}$$

With our fitted parameters:

$$A = 1.8719; B = 0; C = 0.007115 \; \mu m^4; \; E_T = 2.3533 \; eV;$$

We have $n_g = 1.964246$.

And remembering $\xi = 21.65$ we have:

$$\boxed{g = 0.179647;}$$

And

$$\boxed{\Omega_R = 2g \approx 359.29 \; meV}$$

These two calculated values are exceptionally close to the ones retrieved from inspecting the pure electromagnetic dispersion of **Figure 3D** of the main manuscript.

## Section 6. Cauchy-Background-Exciton Jaynes-Cummings Model

To describe the hybridization between the intrinsic photonic branch of the crystal and the fundamental excitonic transition, we consider an effective two-level coupled-oscillator Hamiltonian including the energy $E_b(\boldsymbol{k})$ of the uncoupled photonic energy, as determined in the main text, and the fundamental exciton as a dispersionless state with energy $E_t$. In the ordered basis formed by the non-resonant photonic excitation and the fundamental exciton, the effective Hermitian Hamiltonian reads

$$H(k) = \begin{pmatrix} E_b(k) & g \\ g & E_T \end{pmatrix} \tag{47}$$

Here $g$ is the photon-exciton coupling energy, set to 179.6 meV in the present calculation, while $E_t = 2.3533$ eV. Diagonalization of $H(k)$ gives the characteristic equation

$$[E - E_b(k)](E - E_T) - g^2 = 0, \tag{48}$$

and hence the lower and upper polariton energies

$$E_{\pm}(k) = \frac{E_b(k)+E_T}{2} \pm \sqrt{\frac{[E_b(k)-E_T]^2}{4} + g^2} \tag{49}$$

The resulting dispersions are shown in **Fig. S6a**, together with the uncoupled photonic branch $E_b(k)$ (blue dashed line) and the exciton energy $E_t$ (gray dashed line). The hybrid branches exhibit an avoided crossing in the region where the uncoupled energies approach one another, as expected for coherent photon-exciton coupling.

The zero-detuning wavevector $k_0$ is defined by the condition

$$E_b(k_0) = E_T, \qquad k_0 = \frac{E_T \, n_b(E_T)}{\hbar c}. \tag{50}$$

With the above parameters, $k_0 \simeq 23.42\ \mu\mathrm{m}^{-1}$. At this point the eigenenergies simplify to $E_{\pm}(k_0) = E_T \pm g$, giving 2.174 eV for the lower polariton and 2.533 eV for the upper polariton. Their separation is $2g = 359$ meV.

The corresponding normalized eigenvectors can be written in the photon-exciton basis as

$$\mathbf{v}_{\pm}(k) = \begin{pmatrix} C_{\pm}(k) \\ X_{\pm}(k) \end{pmatrix}, \qquad \left|C_{\pm}(k)\right|^2 + \left|X_{\pm}(k)\right|^2 = 1. \tag{51}$$

Defining the detuning $\Delta(k) = E_b(k) - E_t$, the Hopfield fractions of the normalized eigenstates are

$$\left|C_{\pm}(k)\right|^2 = \frac{1}{2}\left[1 \pm \frac{\Delta(k)}{\sqrt{\Delta^2(k)+4g^2}}\right], \qquad \left|X_{\pm}(k)\right|^2 = 1 - \left|C_{\pm}(k)\right|^2. \tag{52}$$

The plus and minus signs refer, respectively, to the upper and lower polariton eigenstates. As shown in **Fig. S6b**, the two fractions exchange across the avoided crossing: the lower polariton is predominantly photonic for negative detuning and predominantly excitonic for positive detuning, with the reverse evolution for the upper polariton. At $k = k_0$, both eigenstates have equal photonic and excitonic fractions, $|C_{\pm}(k_0)|^2 = |X_{\pm}(k_0)|^2 = 1/2$.

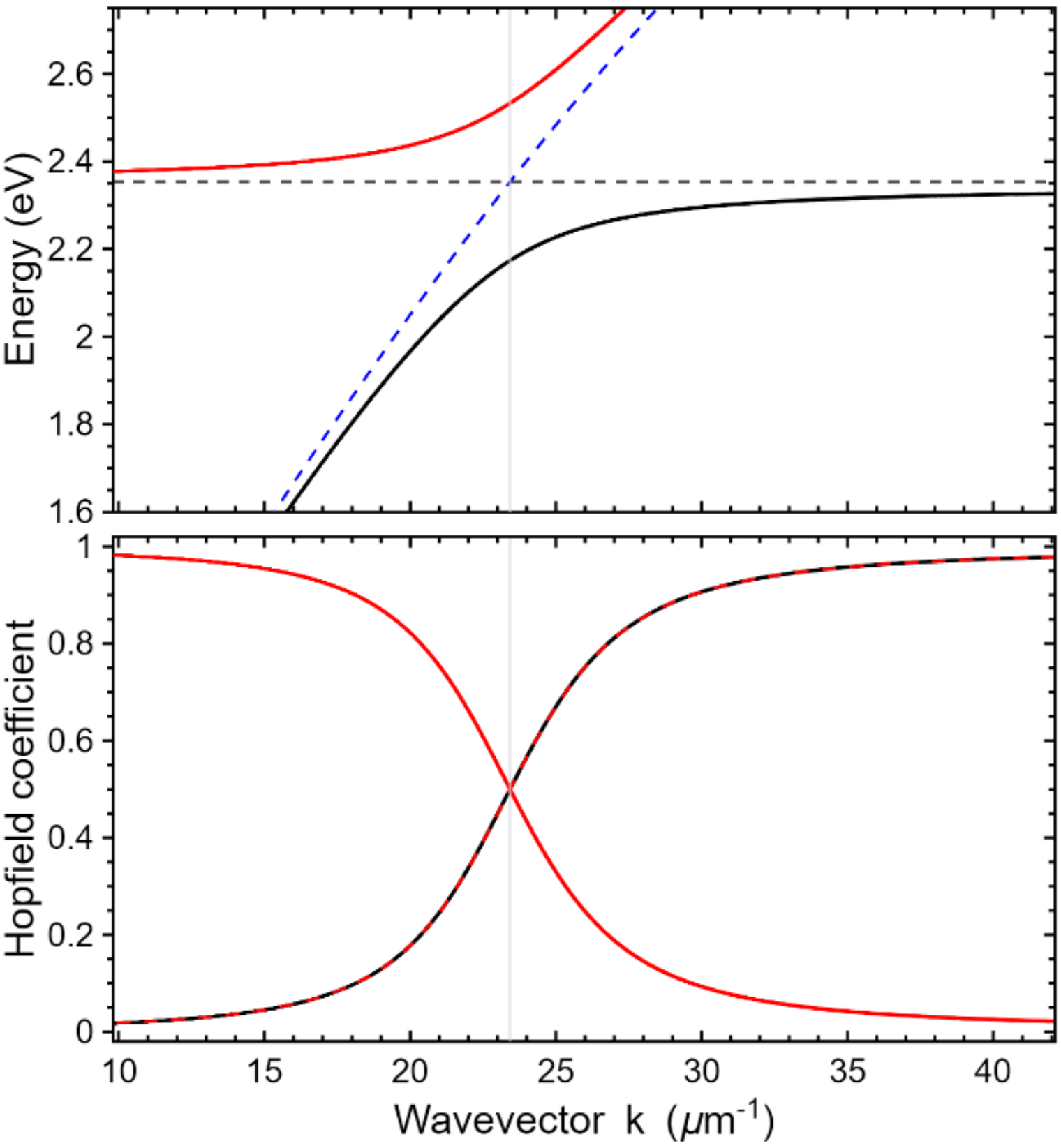

**Figure S6. Cauchy-background–exciton polariton dispersion and Hopfield coefficients.** (a) Eigenenergies of the effective Hermitian $2 \times 2$ Hamiltonian, showing the lower (black solid line) and upper (red solid line) polariton branches. The blue dashed curve is the uncoupled photonic dispersion $E_b(k)$ determined from the Cauchy background, and the gray dashed horizontal line marks $E_t$. The avoided crossing is centered at the zero-detuning wavevector $k_0$. (b) Photonic ($|C_{\pm}|^2$) and excitonic ($|X_{\pm}|^2$) Hopfield fractions calculated from the normalized polariton eigenvectors, showing equal mixing at $k_0$ and the exchange of character across the hybridization region.

## Section 7. Jaynes-Cummings Hamiltonian incorporating additional phononic modes

### Identification of phonons from Raman spectroscopy

The presence of residual dips in the reflectance spectra that are not captured by the single-oscillator SMM model of **Fig. S6** suggests that additional physical mechanisms must be considered. In particular, we hypothesize that these features originate from phonon-assisted replicas of the transverse exciton at energy $E_T$. Within this picture, a dielectric response based on a single Lorentz oscillator is intrinsically unable to reproduce such contributions, as it neglects vibronic coupling between the excitonic transition and lattice vibrations.

To identify the relevant phonon energies, we performed Raman spectroscopy measurements, reported in Fig. S7. The Raman peaks were identified through an automated peak-finding procedure applied to the measured spectra, after appropriate preprocessing. The extracted peak positions, together with their corresponding energies, intensities, widths, and prominences, are reported in **Table S4**.

A comparison between the Raman-active phonon energies and the energy detuning between the exciton and the unexplained reflectance dips reveals two particularly relevant candidates. Specifically, the energy differences $\Delta E$ extracted from the optical spectra are found to be in close agreement with Raman modes at ~24.2 meV and ~36.9 meV. These modes are therefore identified as the most likely phonons responsible for the observed vibronic replicas of the transverse exciton.

Based on this analysis, these phonon energies are included in the extended dielectric model through additional phonon-assisted contributions, enabling a more accurate description of the optical response beyond the single-Lorentzian approximation.

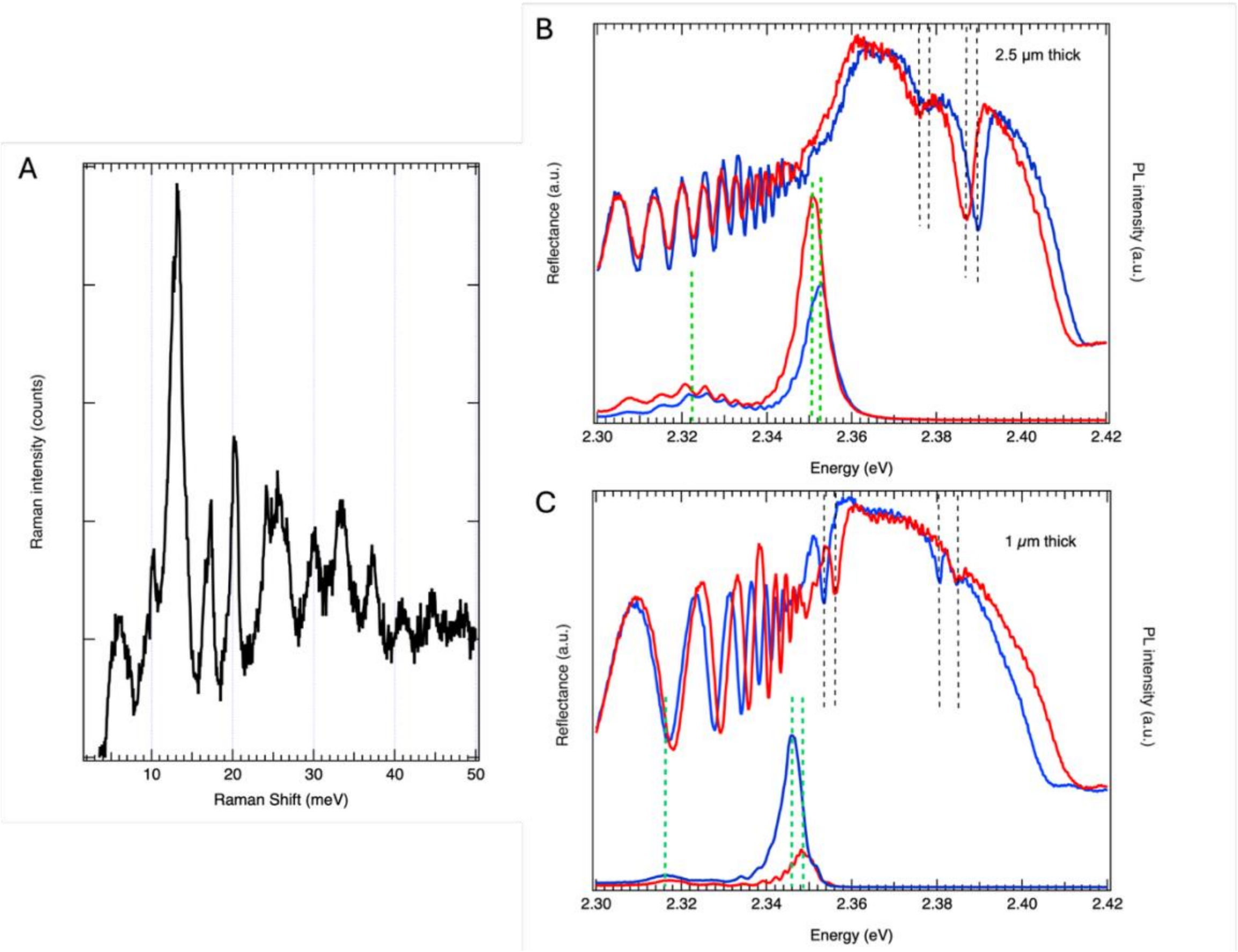

**Figure S7.** A) Phonon modes recorded with resonant Raman scattering (excitation wavelength 442 nm) from 2D $PEA_2PbI_4$ microcrystals at T=4K. B-C) Reflectance and PL spectra recorded with two orthogonal in-plane linear polarisations (shown in red and blue) that align with the edges of the microcrystal. A polarization dependent shift of the dips in reflectance and the PL peak maximum is evident.

**Table S4.** Raman peak positions extracted from Figure S7

| Peak position ($cm^{-1}$) | Width ($cm^{-1}$) | Peak energy (meV) | Width (meV) |
| --- | --- | --- | --- |
| 82.23 | 9.84 | 10.3 | 1.22 |
| 101.81 | 14.39 | 12.6 | 1.78 |
| 139.98 | 9.25 | 17.4 | 1.15 |
| 165.64 | 5.19 | 20.5 | 0.64 |
| 195.62 | 21.43 | 24.2 | 2.66 |
| 240.59 | 11.40 | 29.9 | 1.41 |
| 267.33 | 18.23 | 33.1 | 2.26 |
| 297.83 | 12.54 | 36.9 | 1.55 |
| 331.07 | 8.62 | 41.0 | 1.07 |

## Discrete multi-mode phonon-assisted excitonic model with Franck-Condon-like weighting

After the identification of the Raman-active phonon modes, we construct an excitonic model that explicitly incorporates their contribution to the optical response. The approach is inspired by the Franck-Condon framework, while extending it to a discrete multi-mode scenario directly grounded on experimentally measured phonon energies.

The dielectric response is modeled as the superposition of a Cauchy background and a set of phonon-dressed excitonic resonances, expressed as:

$$\varepsilon(\omega) = \varepsilon_{\mathrm{B}}(\omega) + \sum_j w_j \frac{g\left(E_{L,j}^2 - E_{T,j}^2\right)}{E_{T,j}^2 - E^2 + i\Gamma_j E}, \tag{53}$$

where $\varepsilon_{\mathrm{B}}$ is the Cauchy background, $g$ is the oscillator strength, and $\Gamma_j$ is the damping factor of the $j$-th excitonic replica. The resonance energies are defined as

$$E_{T,j} = E_t + \Omega_j, \qquad E_{L,j} = E_l + \Omega_j \tag{54}$$

where $E_t$ and $E_l$ are the transverse and longitudinal exciton energies, respectively, and $\Omega_j$ are the phonon energies extracted from Raman spectroscopy. The coefficients $w_j$ represent Franck-Condon-like weights, accounting for the relative strength of each phonon-dressed transition.

Here, phonon energies $\Omega_j$ are directly selected from the experimentally measured Raman spectrum. In particular, we focus on those modes whose energies, when added to the fundamental exciton energy $E_T$, fall in proximity to the spectral region where additional dips are observed in the reflectance spectra (**Figure S8**).

Among the identified Raman modes, the peaks at 24.2 meV and 36.9 meV emerge as the most relevant candidates, as they provide the closest correspondence with the missing short-wavelength features in the simulated optical response.

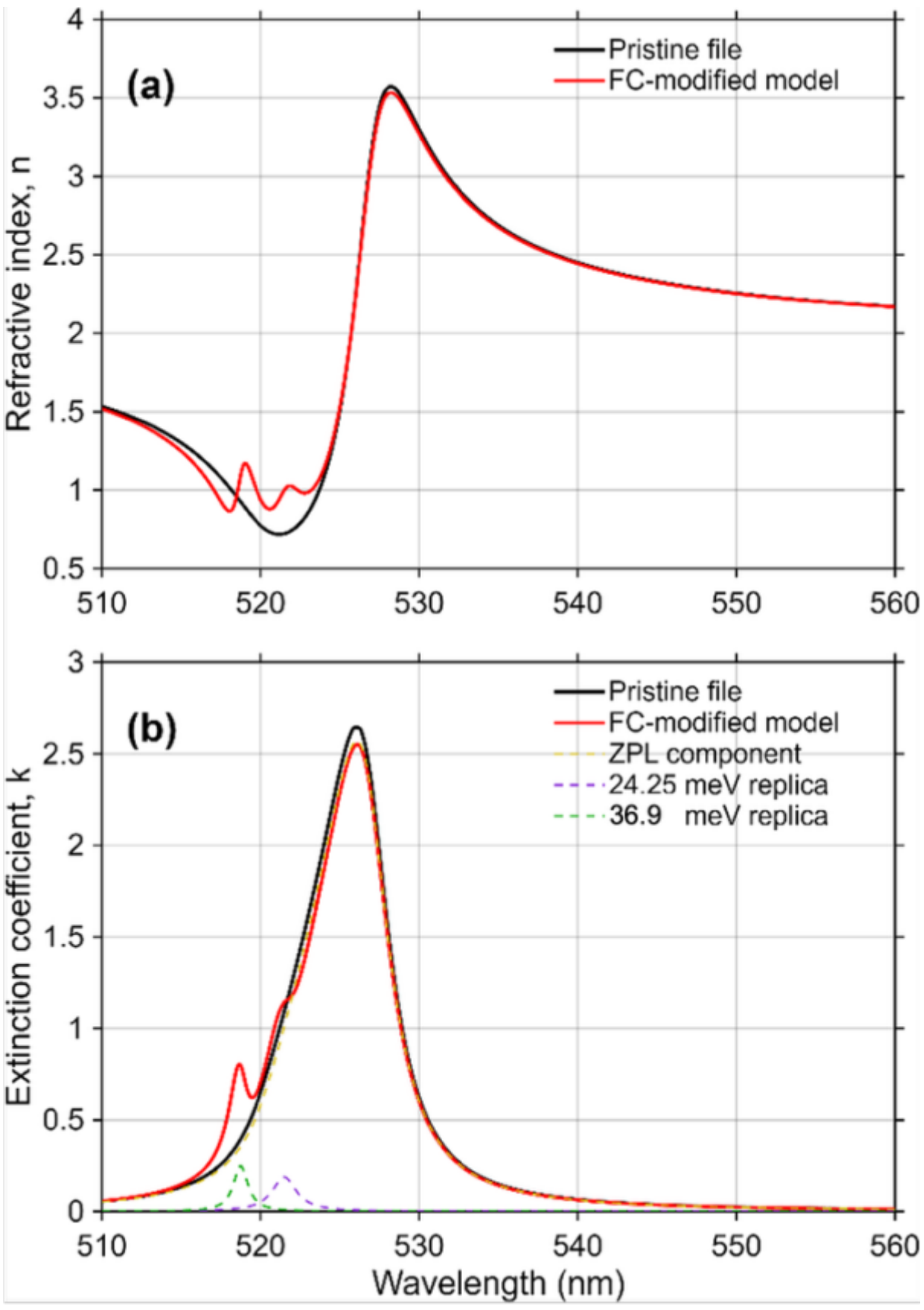

**Figure S8. Franck-Condon modification of the optical constants**. (a) Refractive index, n, of the pristine material compared with the Franck-Condon-modified model. (b) Extinction coefficient, κ, showing the corresponding modification of the excitonic resonance. The dashed curves indicate the individual Franck-Condon contributions associated with the zero-phonon line (ZPL) and the phonon-dressed replicas at 24.25 meV and 36.9 meV.

The resulting modified dielectric function, shown in Figure S8, is then employed within the scattering matrix method (SMM), replacing the single-oscillator description used in the previous section. The inclusion of the additional oscillator, corresponding to the Raman-active phonon mode identified above, enables the simulated reflectance (black curve) to accurately reproduce the spectral position of the reflection dip at 2.38 eV that was not captured by the single-oscillator model.

This result provides a strong validation of the proposed interpretation: the additional dips observed in the experimental reflectance (red curve) originate from phonon replicas of the transverse exciton. Their energies, independently determined from Raman spectroscopy, are fully consistent with the spectral positions required to reproduce the optical response within the SMM framework.

## Jaynes-Cummings formalism for phonon-dressed states

While the dielectric model developed above successfully reproduces the experimental reflectance spectra and naturally accounts for the additional phonon-assisted features observed in the optical response, it does not explicitly reveal the hybrid nature of the underlying eigenstates. In particular, the dielectric description treats the excitonic resonances as contributions to an effective susceptibility, making it difficult to directly quantify the photonic and excitonic character of the resulting modes.

To obtain a complementary quantum-mechanical description of the system, we reformulate the problem within a non-Hermitian Jaynes-Cummings framework. In this picture, the cavity photon is treated as an independent degree of freedom interacting with the fundamental excitonic transition and with the phonon-assisted excitonic replicas identified through Raman spectroscopy. This approach enables a direct calculation of both the polaritonic eigenenergies and the corresponding Hopfield coefficients.

The basis adopted for the Hamiltonian is

$$\mathbf{v}_n = \begin{pmatrix} C_n \\ X_{0,n} \\ X_{1,n} \\ X_{2,n} \end{pmatrix} \tag{55}$$

where $|C\rangle$ denotes the cavity photon mode, $|X_0\rangle$ represents the fundamental exciton, and $|X_1\rangle$ and $|X_2\rangle$ correspond to the phonon-assisted replicas associated with the Raman modes at 24.2 meV and 36.9 meV, respectively (we note that due to the introduction of an additional exciton replica the assignment of $X_n$ is shifted here by one with respect to the 3 x 3 Hamiltonian discussed in the main text.

Within this basis, the system is described by the non-Hermitian Hamiltonian

$$H(k) = \begin{pmatrix} E_C(k) - i\gamma_C(k)/2 & g_0 & g_1 & g_2 \\ g_0 & E_{X_0} - i\Gamma_0/2 & 0 & 0 \\ g_1 & 0 & E_{X_1} - i\Gamma_1/2 & 0 \\ g_2 & 0 & 0 & E_{X_2} - i\Gamma_2/2 \end{pmatrix} \tag{56}$$

where $E_C(k)$ is the bare cavity dispersion reconstructed from the Cauchy background refractive index, while $\gamma_C(k)$ is the corresponding cavity linewidth extracted from the optical model. The excitonic energies are given by

$$E_{X_j} = E_T + \Omega_j \tag{57}$$

with $E_T$ the fundamental transverse exciton energy and $\Omega_j$ the phonon energies determined from Raman spectroscopy. The quantities $\Gamma_j$ denote the damping factors associated with the three excitonic resonances. For consistency with the dielectric model introduced in Section 5, the same damping parameters employed in the Franck-Condon-inspired dielectric function are adopted here, namely

$$\Gamma_j = \{\Gamma_0, \Gamma_1, \Gamma_2\}$$

where $\Gamma_0$ corresponds to the fundamental exciton linewidth and $\Gamma_1$, $\Gamma_2$ describe the phonon-dressed replicas.

The off-diagonal terms $g_0$, $g_1$, and $g_2$ represent the coupling strengths between the cavity photon and the three excitonic resonances. The absence of direct coupling terms between different excitonic states reflects the physical assumption that the phonon-assisted replicas do not interact directly with one another, but rather hybridize through their common interaction with the cavity field. Consequently, only photon-exciton interaction terms are retained in the Hamiltonian.

The complex eigenvalues of Eq. (56) are obtained by solving

$$H(k)\, \mathbf{v}_n(k) = \tilde{E}_n(k)\, \mathbf{v}_n(k), \tag{58}$$

where

$$\tilde{E}_n(k) = E_n(k) - i\Gamma_n^{(\text{pol})}(k)/2. \tag{59}$$

The real parts $E_n(k)$ define the polaritonic dispersion branches, while the imaginary parts provide the linewidths of the corresponding hybrid modes.

The associated eigenvectors can be written as

$$\mathbf{v}_n = \begin{pmatrix} C_n \\ X_{0,n} \\ X_{1,n} \\ X_{2,n} \end{pmatrix} \tag{60}$$

where each component quantifies the contribution of one bare state to the corresponding polaritonic eigenmode. The Hopfield coefficients are then defined as

$$|C_n|^2, \qquad |X_{0,n}|^2, \qquad |X_{1,n}|^2, \qquad |X_{2,n}|^2$$

providing a direct measure of the photonic content, the fundamental excitonic fraction, and the phonon-assisted excitonic fractions of each polaritonic branch.

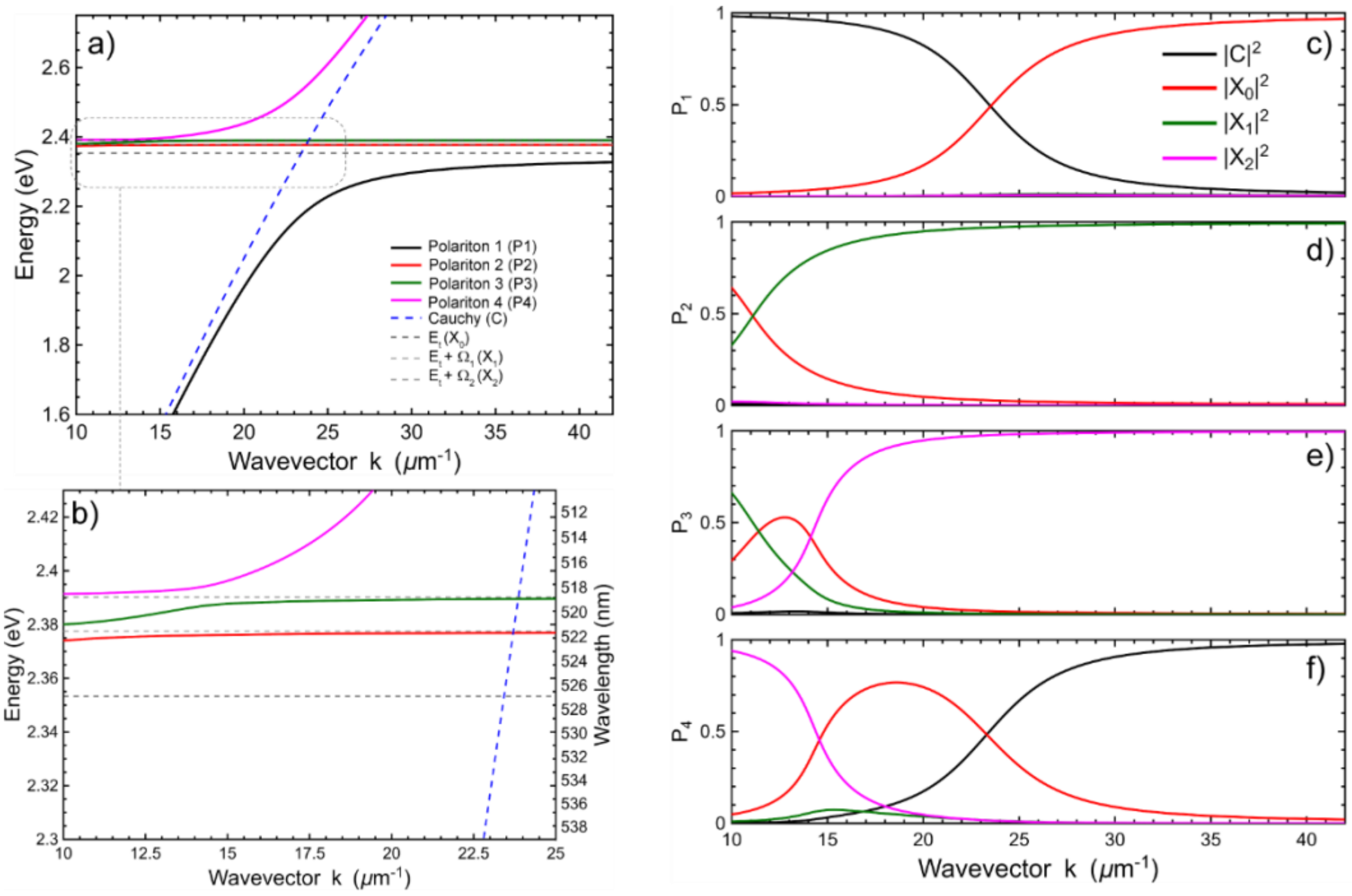

**Figure S9. Non-Hermitian Jaynes-Cummings description of the phonon-dressed polaritonic system**. (a) Real part of the eigenvalues of the $4 \times 4$ Hamiltonian, showing the four polaritonic branches generated by the coupling between the Fabry-Pérot cavity mode, the fundamental exciton, and two phonon-assisted excitonic replicas. (b) Zoom of the spectral region where the phonon-assisted replicas become visible. (c-f) Hopfield coefficients of the four polaritonic eigenstates $P_1$-$P_4$, reporting the relative photonic, fundamental-excitonic, and phonon-replica contributions.

The dispersion obtained from the real part of the eigenvalues of the full $4 \times 4$ non-Hermitian Hamiltonian is reported in **Fig. S9a**. The four eigenvalue branches, labelled $P_1$-$P_4$, arise from the hybridization between the Fabry-Pérot cavity mode, the fundamental exciton $X_0$, and the two phonon-assisted excitonic replicas $X_1$ and $X_2$. The main lower and upper polaritonic branches are still dominated by the coupling between the cavity photon and the fundamental exciton. However, the contribution of the phonon replicas becomes appreciable in the zoomed spectral region shown in **Fig. S9b**.

In this region, two additional avoided crossings are observed. They originate from the interaction between the cavity mode and the phonon-dressed excitonic states located at $E_T + \Omega_1 = 2.3776$ eV and $E_t + \Omega_2 = 2.3902$ eV, corresponding to wavelengths of approximately 521.5 nm and 518.8 nm, respectively. These energies are directly obtained by adding the Raman shifts of 24.2 meV and 36.9 meV to the fundamental transverse exciton energy $E_t = 2.3533$ eV. The zoom therefore highlights the spectral region in which the phonon-assisted replicas perturb the otherwise smooth exciton-photon polaritonic dispersion.

The eigenvectors of the same Hamiltonian provide the Hopfield coefficients reported in **Fig. S9c-f**.

The coefficients associated with $P_1$, shown in **Fig. S9c**, reproduce the standard two-level polaritonic behaviour discussed previously. Below approximately $23\ \mu\mathrm{m}^{-1}$, this branch is predominantly photonic, as indicated by the large value of $|C|^2$. Above this region, the branch progressively acquires the character of the fundamental exciton, with $|X_0|^2$ becoming dominant.

The second eigenstate, $P_2$, reported in **Fig. S9d**, is mainly associated with the first phonon-dressed replica. Its Hopfield coefficients show that the $|X_1|^2$ component rapidly becomes dominant, while the photonic and fundamental-excitonic fractions remain comparatively small. This behaviour identifies $P_2$ as a weakly hybridized phonon-dressed excitonic branch.

The third eigenstate, $P_3$, shown in **Fig. S9e**, is instead dominated at large wavevectors by the second phonon-assisted replica, as demonstrated by the strong increase of $|X_2|^2$. At lower wavevectors, this branch contains a mixed contribution from $X_0$ and $X_1$, reflecting the proximity of the two phonon-dressed resonances in the narrow spectral window around the exciton.

Finally, the fourth eigenstate, $P_4$, reported in **Fig. S9f**, represents the upper polaritonic branch. At low wavevectors it is largely associated with the second phonon-assisted replica, while around the exciton–photon anticrossing region it acquires a substantial fundamental-excitonic contribution. At larger wavevectors, the photonic fraction becomes dominant, consistently with the high-energy branch evolving towards the bare cavity mode.

Overall, the Hopfield analysis shows that the phonon replicas generate distinct hybrid eigenstates with well-defined excitonic and phonon-dressed character. The $4 \times 4$ Jaynes-Cummings formalism therefore provides a direct microscopic interpretation of the additional structures observed in the phonon-assisted optical dispersion.

## Comparison between phonon-dressed Lorentz-Cauchy model and Jaynes-Cummings approach

**Figure S10** provides the most direct comparison between the optical reconstruction based on the phonon-assisted dielectric function of Eq. (24) and the quantum description obtained from the non-Hermitian $4 \times 4$ Jaynes–Cummings Hamiltonian.

The grey symbols represent the optical dispersion reconstructed through the scattering-matrix method using the dielectric function that incorporates the two Raman-identified phonon replicas. The coloured solid lines correspond instead to the real parts of the eigenvalues of the coupled exciton-photon Hamiltonian.

At first sight, the overall dispersion appears very similar to the conventional two-level polaritonic picture. The dominant anticrossing between the cavity mode and the fundamental exciton still governs the global structure of the spectrum, producing the lower and upper polaritonic branches. However, a closer inspection reveals additional features that become evident only in the magnified view of **Fig. S10b**.

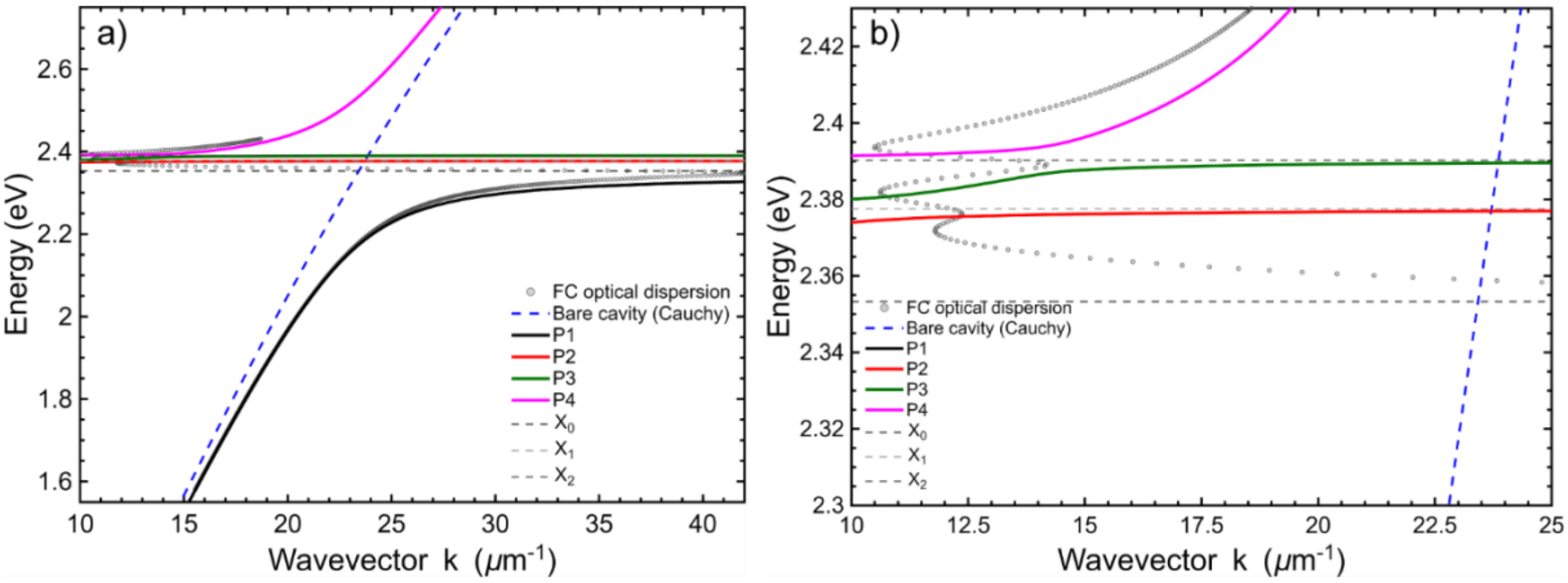

**Figure S10. Comparison between the phonon-assisted optical dispersion and the non-Hermitian $4 \times 4$ Jaynes-Cummings model.** (a) Overlay between the optical dispersion reconstructed from the phonon-assisted dielectric function (grey symbols) and the polaritonic branches obtained from the diagonalization of the non-Hermitian $4 \times 4$ Hamiltonian. The blue dashed line represents the bare cavity mode, while the horizontal dashed lines indicate the fundamental exciton and its two phonon-assisted replicas. (b) Magnified view of the spectral region where the phonon replicas become relevant. The optical dispersion exhibits two additional deviations from the single-exciton polaritonic picture, which are quantitatively reproduced by the quantum model as two secondary avoided crossings generated by the coupling between the cavity mode and the phonon-dressed excitonic states.

In the zoomed region, the optical dispersion no longer follows the smooth behaviour expected for a single exciton coupled to a cavity mode. Instead, two additional perturbations emerge in correspondence with the energies of the phonon-assisted replicas identified by Raman spectroscopy. These perturbations are reproduced by the quantum model as two secondary avoided crossings located at $E_T + \Omega_1 = 2.3776$ eV and $E_T + \Omega_2 = 2.3902$ eV, corresponding to wavelengths of approximately 521.5 nm and 518.8 nm, respectively.

The physical interpretation is particularly intuitive. In the absence of phonon replicas, the cavity mode encounters only a single excitonic resonance and therefore experiences a single avoided crossing. Once the phonon-assisted states are introduced, the cavity photon effectively encounters three nearby excitonic resonances. As it approaches each of them, hybridization occurs together with additional anticrossings. The optical dispersion therefore acquires a fine structure that directly reflects the vibronic content of the excitonic transition.

The remarkable aspect of **Fig. S10** is that the same fine structure emerges independently from two conceptually different descriptions. In the optical framework, the phonon replicas enter through additional Lorentz oscillators contributing to the dielectric susceptibility. In the quantum framework, the same replicas appear as independent excitonic states coupled to the cavity mode within the Hamiltonian. The quantitative agreement between the two approaches demonstrates that the additional spectral features observed in reflectance are not accidental perturbations or fitting artefacts, but signatures of genuine phonon-dressed polaritonic hybridization.

In other words, the phonon-assisted dielectric response already contains the eigenvalue structure of the enlarged exciton–photon system. The $4 \times 4$ Jaynes-Cummings formalism simply makes this structure explicit, revealing that the weak additional dips observed experimentally correspond to the emergence of new hybrid light-matter eigenstates generated by the interaction between the cavity photon and the vibronic replicas of the exciton.

## Section 8. Phonon-Dressed Polaritonic States

The non-Hermitian $4 \times 4$ Hamiltonian introduced in the previous sections provides a unified description of the interaction between the Fabry–Pérot cavity mode, the fundamental excitonic transition, and its two phonon-assisted replicas. Besides the dominant exciton–photon anticrossing, the resulting eigenvalue dispersion exhibits additional fine structures in the vicinity of the phonon-assisted excitonic resonances. These features appear as relatively weak distortions of the polaritonic branches, predominantly in the low-wavevector region.

To gain further physical insight into their origin, we investigate whether such fine structures can be interpreted as the result of a secondary hybridization process, in which the upper polariton formed by the fundamental exciton–photon interaction subsequently couples to the two phonon-assisted excitonic replicas.

This interpretation follows naturally from the structure of the original $4 \times 4$ Hamiltonian. Although the fundamental exciton and its replicas are not directly coupled to one another, they all interact with the same cavity photon. Consequently, the photonic component provides a common coupling channel through which the different excitonic resonances can indirectly influence one another.

We first consider the reduced exciton-photon subsystem, described by the non-Hermitian $2 \times 2$ Hamiltonian

$$H_2(k) = \begin{pmatrix} \tilde{E}_C(k) & g_0 \\ g_0 & \tilde{E}_{X_0} \end{pmatrix}, \tag{61}$$

where $\tilde{E}_C(k)$ and $\tilde{E}_{X_0}$ denote the complex bare cavity and fundamental exciton energies, respectively, and $g_0$ is their coupling strength.

Diagonalization of $H_2(k)$ yields the two fundamental polaritonic branches, $\tilde{E}_{LP}^{(0)}(k)$ and $\tilde{E}_{UP}^{(0)}(k)$.

The corresponding upper polariton eigenstate can be expressed as

$$\left| UP^{(0)}(k) \right\rangle = C_{UP}^{(0)}(k) | C \rangle + X_{UP}^{(0)}(k) | X_0 \rangle \tag{62}$$

where $C_{UP}^{(0)}(k)$ and $X_{UP}^{(0)}(k)$ are the photonic and fundamental-excitonic amplitudes, respectively.

Importantly, $\left| UP^{(0)} \right\rangle$ is already a hybrid light-matter state. Its dispersion incorporates the interaction between the cavity photon and the fundamental exciton before the phonon-assisted replicas are introduced.

We now construct an effective three-state description using the basis

$$\mathcal{B}_{\mathrm{eff}} = \left\{ \left| UP^{(0)} \right\rangle, | X_1 \rangle, | X_2 \rangle \right\} \tag{63}$$

where $| X_1 \rangle$ and $| X_2 \rangle$ represent the excitonic replicas associated with the Raman-active phonon energies $\Omega_1 = 24.2$ meV and $\Omega_2 = 36.9$ meV.

Within this basis, the effective non-Hermitian Hamiltonian reads

$$\boxed{H_{\mathrm{eff}}(k) = \begin{pmatrix} \tilde{E}_{UP}^{(0)}(k) & G_1(k) & G_2(k) \\ G_1(k) & \tilde{E}_{X_1} & 0 \\ G_2(k) & 0 & \tilde{E}_{X_2} \end{pmatrix}} \tag{64}$$

with

$$\tilde{E}_{X_j} = E_T + \Omega_j - i \frac{\Gamma_j}{2}. \tag{65}$$

The eigenvalue problem is therefore

$$H_{\mathrm{eff}}(k)\,\mathbf{q}_n(k) = \tilde{\mathcal{E}}_n(k)\,\mathbf{q}_n(k), \tag{66}$$

where

$$\mathbf{q}_n(k) = \begin{pmatrix} U_n(k) \\ X_{1,n}(k) \\ X_{2,n}(k) \end{pmatrix}. \tag{67}$$

The three complex eigenvalues $\tilde{\mathcal{E}}_n(k)$ describe the resulting hybrid branches, while the corresponding eigenvectors determine their composition in terms of the pre-existing upper polariton and the two phonon-assisted excitonic states.

A central aspect of the reduced description concerns the definition of the effective coupling strengths $G_1(k)$ and $G_2(k)$.

In the original $4 \times 4$ Hamiltonian, the phonon-assisted excitonic replicas interact directly with the bare cavity photon through the coupling parameters $g_1$ and $g_2$. No direct interaction between the different excitonic resonances is introduced.

When the bare cavity photon is replaced by the already hybridized upper polariton, the interaction with each replica must therefore be mediated exclusively by the photonic component of that polariton.

To demonstrate this, we consider the original photon–replica interaction term

$$H_{\mathrm{int},j} = g_j\left(|C\rangle\langle X_j| + |X_j\rangle\langle C|\right). \tag{68}$$

Since the upper polariton contains the cavity-photon amplitude $C_{UP}^{(0)}(k)$, its coupling to the $j$-th replica is obtained by projecting the original photon-replica interaction onto the upper polariton state.

For the complex-symmetric non-Hermitian Hamiltonian considered here, the transformation is performed using eigenvectors normalized according to the complex-orthogonal convention, $\mathbf{v}^T\mathbf{v} = 1$.

The resulting effective coupling is

$$\boxed{G_j(k) = g_j C_{UP}^{(0)}(k), \qquad j = 1,2.} \tag{69}$$

Thus, the effective polariton-replica coupling is entirely determined by the original photon-exciton coupling strength and by the photonic amplitude of the unperturbed upper polariton.

This implies that the phonon-assisted replicas interact with the upper polariton only through the cavity-photon component contained in its hybrid wavefunction.

Consequently, even though the bare coupling coefficients $g_1$ and $g_2$ are independent of wavevector, the effective couplings $G_1(k)$ and $G_2(k)$ acquire a wavevector dependence through $C_{UP}^{(0)}(k)$.

This provides a natural explanation for the varying strength of the secondary hybridization features across momentum space.

The effective Hamiltonian can be understood as a projection of the original $4 \times 4$ problem onto the subspace spanned by $|UP^{(0)}\rangle$, $|X_1\rangle$, and $|X_2\rangle$. In this projection, the lower polariton $|LP^{(0)}\rangle$ and its residual couplings to the phonon-assisted replicas are neglected.

The resulting three-state model is therefore an approximate reduction of the full Hamiltonian, expected to be accurate where the upper polariton is energetically close to the replicas and the lower polariton is sufficiently detuned.

The real parts of the eigenvalues of calculated by solving the $3 \times 3$ Hamiltonian through the eigenvalue equation $H_{\text{eff}}(k)\,\mathbf{q}_n(k) = \tilde{\mathcal{E}}_n(k)\,\mathbf{q}_n(k)$ are compared with the corresponding branches of the full $4 \times 4$ Hamiltonian in **Fig. S11a**.

The solid curves represent the three upper branches $P_2$, $P_3$, and $P_4$ of the full Hamiltonian, while the dashed curves correspond to the three eigenvalues $Q_1$, $Q_2$, and $Q_3$ of the effective model. The dotted blue curve indicates the unperturbed upper polariton dispersion $\text{Re}\left[\tilde{E}_{UP}^{(0)}(k)\right]$.

A remarkable agreement is obtained between the two descriptions. In particular, the effective model reproduces the characteristic curvature of the intermediate branches and the evolution of the uppermost polaritonic branch.

Over the interval $10 \leq k \leq 25 \mu\text{m}^{-1}$, the maximum absolute difference between the real eigenenergies of the corresponding branches is approximately $2.4$ meV.

The physical origin of the fine structure becomes particularly transparent when considering the unperturbed upper polariton dispersion. As the wavevector increases, this branch approaches and crosses the energies of the two phonon-assisted excitonic resonances.

In the absence of the replica couplings, these crossings would occur without additional hybridization. Once the effective coupling terms $G_1(k)$ and $G_2(k)$ are introduced, the interacting states undergo a redistribution of their eigenenergies, producing the secondary level repulsion and the characteristic bending observed in the complete polaritonic dispersion.

Importantly, the relevant dispersive state is not the bare cavity photon itself, but the upper polariton already formed through its interaction with the fundamental exciton.

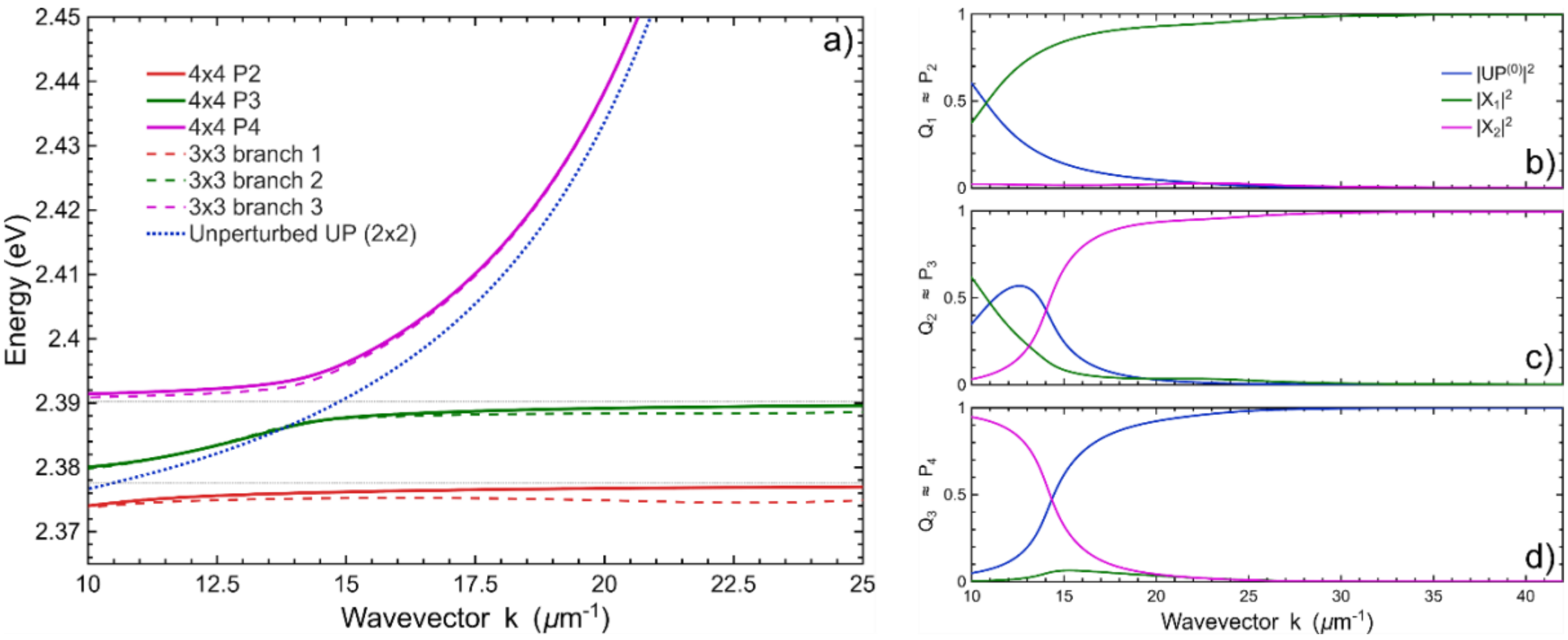

**Figure S11. Effective three-state description of phonon-dressed polaritonic states.** (a) Comparison between the three upper polaritonic branches of the full non-Hermitian $4 \times 4$ Hamiltonian (solid lines) and the eigenvalues of the effective $3 \times 3$ Hamiltonian (dashed lines). The blue dotted curve represents the unperturbed upper polariton dispersion obtained from the fundamental exciton–photon $2 \times 2$ Hamiltonian. Horizontal dotted lines indicate the energies of the two phonon-assisted excitonic replicas. (b–d) Effective Hopfield coefficients of the three eigenstates $Q_1$, $Q_2$, and $Q_3$, corresponding approximately to $P_2$, $P_3$, and $P_4$, respectively. Blue, green, and magenta curves indicate the relative contributions of the unperturbed upper polariton, the first phonon-assisted replica, and the second phonon-assisted replica. The redistribution of these components reveals the secondary hybridization responsible for the fine structure of the polaritonic dispersion.

Further insight into the hybrid nature of these states is provided by the eigenvectors of the effective Hamiltonian.

For each eigenstate $Q_n$, the normalized right-eigenvector components define the effective Hopfield weights

$$|U_n(k)|^2, \qquad |X_{1,n}(k)|^2, \qquad |X_{2,n}(k)|^2, \tag{70}$$

subject to the normalization condition

$$|U_n(k)|^2 + |X_{1,n}(k)|^2 + |X_{2,n}(k)|^2 = 1. \tag{71}$$

These quantities describe the relative composition of each hybrid state within the effective three-state basis.

**Figure S11b-d** show the corresponding Hopfield coefficients.

The lowest branch $Q_1$, approximately corresponding to $P_2$, progressively acquires the character of the first phonon-assisted excitonic replica, $X_1$, as the wavevector increases. The intermediate branch $Q_2$, approximately corresponding to $P_3$, exhibits a more complex redistribution involving the upper polariton and both phonon-assisted excitonic states. At larger wavevectors, its character becomes predominantly associated with the second replica, $X_2$. Finally, the uppermost branch $Q_3$, corresponding to $P_4$, evolves from a predominantly $X_2$-like state at low wavevectors towards a state overwhelmingly dominated by the unperturbed upper polariton component.

This progression reproduces the main character exchanges already identified through the Hopfield coefficients of the full $4 \times 4$ Hamiltonian. It should be emphasized that the effective coefficients are expressed in a different basis from the original bare-state Hopfield coefficients. In particular, the $|UP^{(0)}\rangle$ contribution already contains both photonic and fundamental-excitonic amplitudes. Nevertheless, the consistency of the character exchange and branch evolution between the two descriptions provides further support for the proposed physical interpretation.

The combined analysis of eigenenergies and eigenvectors establishes a consistent physical picture of the additional polaritonic fine structure. The fundamental exciton-photon interaction first produces the conventional lower and upper polariton branches. The upper polariton, which retains a finite photonic component, can subsequently interact with the phonon-assisted excitonic replicas through the same cavity-mediated coupling mechanism already contained in the full Hamiltonian. The resulting interaction produces additional hybrid states whose compositions evolve continuously across the corresponding resonance regions.

This picture explains why the fine structure becomes most evident at wavevectors substantially smaller than the zero-detuning wavevector of the bare cavity and the fundamental exciton: the upper polariton dispersion can approach the replica energies even when the bare cavity mode itself remains strongly detuned from them. The effective three-state description therefore reveals that the additional structures in the polaritonic dispersion can be interpreted as a secondary hybridization of an already formed exciton–photon polariton with phonon-assisted excitonic resonances.

Within the present effective model, these hybrid eigenstates may be identified as ***phonon-dressed polaritonic states***, whose dispersive and compositional properties emerge from the combined action of fundamental light–matter coupling and the vibronic structure of the excitonic response.

## Section 9. Construction of the phonoritonic Hamiltonian and mapping of the coupling-induced dispersion

### Construction of the phonoritonic basis

Starting from the UP and MP polaritonic branches obtained through the hybridization of the UP(0) state with the phonon-dressed excitonic resonance at ($E_T$+17.4 meV), we introduce an additional phononic degree of freedom to investigate the possible formation of phonoritons.

Within this framework, the polaritonic eigenstates are described in a composite basis accounting for both the polaritonic excitation and the occupation number of an additional optical phonon mode:

$$\left|P, n_{ph}\right\rangle = \left|P\right\rangle \otimes \left|n_{ph}\right\rangle \tag{72}$$

where P denotes the polaritonic branch (UP or MP), and $n_{\mathrm{ph}}$ represents the phonon occupation number.

We focus on the Raman-active optical phonon mode with energy $\hbar\omega_R = 10.3$ meV, owing to its energetic proximity to the minimum energy separation between the UP and MP branches. By considering the MP state dressed with one additional phonon quantum, we construct a phonon-shifted polaritonic replica, $|MP, 1_{\mathrm{ph}}\rangle$, whose dispersion in the absence of phonoritonic coupling is given by

$$E_{MP,1ph}(k) = E_{MP}(k) + \hbar\omega_R \tag{73}$$

Here, the phonon energy is assumed to be independent of the wavevector over the investigated momentum range, and momentum transfer between the two polaritonic states is neglected.

The introduction of this replica does not itself imply phonoritonic hybridization. Rather, it defines an additional state that can become energetically degenerate with the upper polariton state $|UP, 0_{\mathrm{ph}}\rangle$. The corresponding phonoritonic detuning can be defined as

$$\delta_R(k) = E_{UP}(k) - E_{MP}(k) - \hbar\omega_R \tag{74}$$

The resonance condition for phonoritonic hybridization is therefore fulfilled when

$$E_{UP}(k) - E_{MP}(k) = \hbar\omega_R \tag{75}$$

or, equivalently, when $\delta_R(k) = 0$.

As shown in Figure 5E, the dispersions of the $|UP, 0_{\mathrm{ph}}\rangle$ and $|MP, 1_{\mathrm{ph}}\rangle$ states cross at approximately

$$k_c = 10.5; \mu\mathrm{m}^{-1}$$

$$E_c = 2.38; \mathrm{eV}$$

### Phonoritonic hybridization

To describe the interaction between the two states, we introduce a phenomenological phonoritonic coupling term (Z_R). Within the reduced basis

$$B_{ph} = \left\{\left|UP, 0_{ph}\right\rangle, \left|MP, 1_{ph}\right\rangle\right\} \tag{76}$$

the resulting Hermitian phonoritonic Hamiltonian reads

$$H_{\mathrm{ph}}(k) = \begin{bmatrix} E_{UP}(k) & Z_R \\ Z_R & E_{MP}(k) + \hbar\omega_R \end{bmatrix} \tag{77}$$

The coupling parameter $Z_R$ is assumed to be real and independent of the wavevector in the present phenomenological description.

Diagonalization of this Hamiltonian yields two hybridized eigenstates,

$$\alpha_{\pm}(k)|UP,0_{ph}\rangle + \beta_{\pm}(k)|MP,1_{ph}\rangle \tag{78}$$

with corresponding eigenenergies

$$E_{\pm}(k) = \frac{E_{UP}(k)+E_{MP}(k)+\hbar\omega_R}{2} \pm \sqrt{\frac{[E_{UP}(k)-E_{MP}(k)-\hbar\omega_R]^2}{4} + Z_R^2} \tag{79}$$

These eigenstates represent phonoritonic excitations within the reduced Hamiltonian model, arising from the coherent superposition of a polariton and a phonon-dressed polariton.

The energy separation between the two hybridized branches is consequently given by

$$\sqrt{\delta_R(k)^2 + 4Z_R^2}$$

At the crossing points of the uncoupled dispersions, the phonoritonic detuning vanishes, and Equation (79) reduces to

$$E_c \pm Z_R,$$

The interaction therefore lifts both degeneracies, giving rise to avoided crossings characterized by an energy splitting of

$$\Delta E_{\mathrm{ph}} = 2|Z_R|$$

We note that by introducing larger phonon energies for the excitonic replica, we can also obtain more that one avoided crossing of the of the $|UP,0_{\mathrm{ph}}\rangle$ and $|MP,1_{\mathrm{ph}}\rangle$ dispersions.

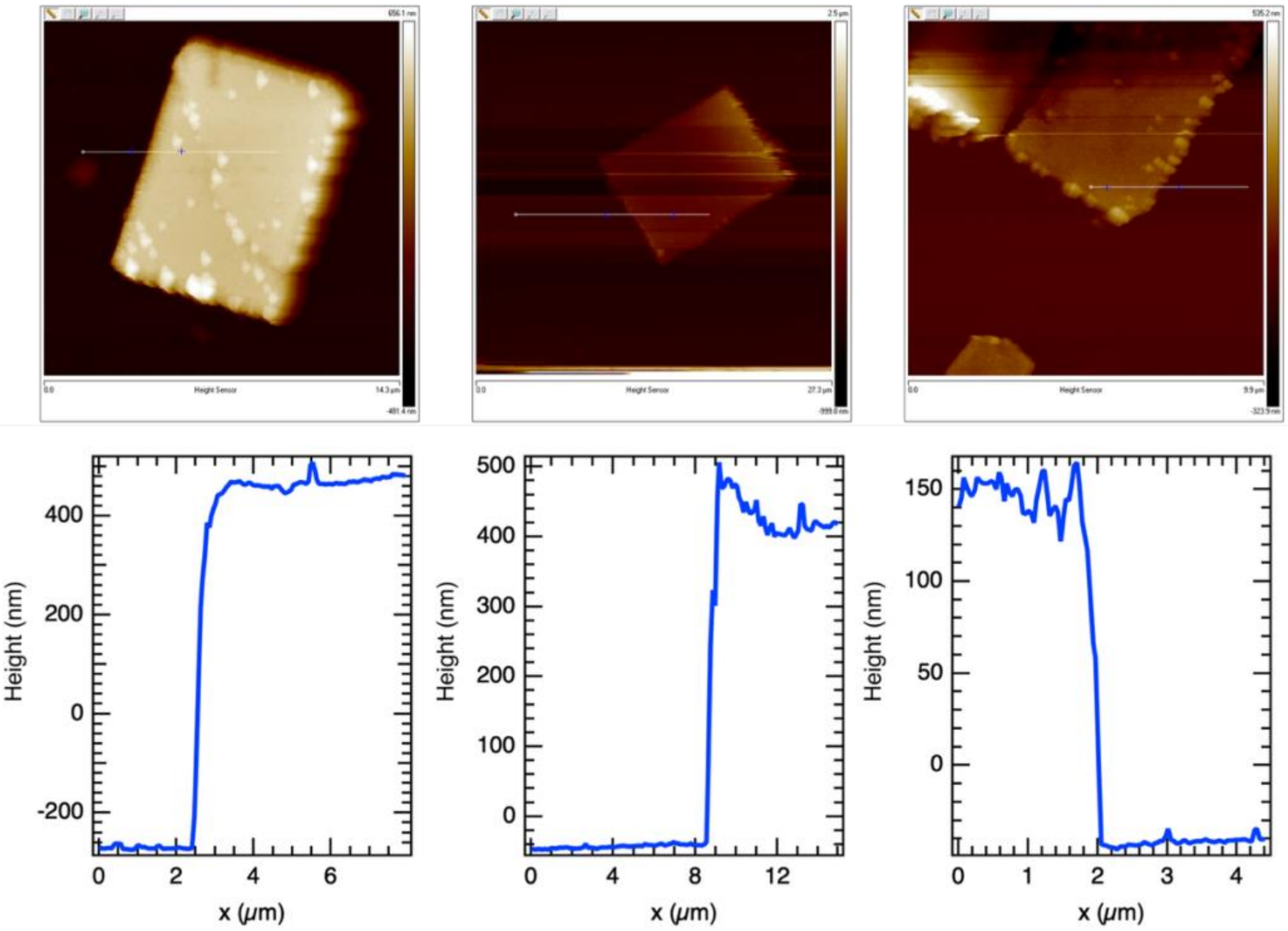

**Figure S12.** Atomic force microscopy (AFM) topography and height profiles along the indicated lines of the three microcrystals discussed in Figure 5C.

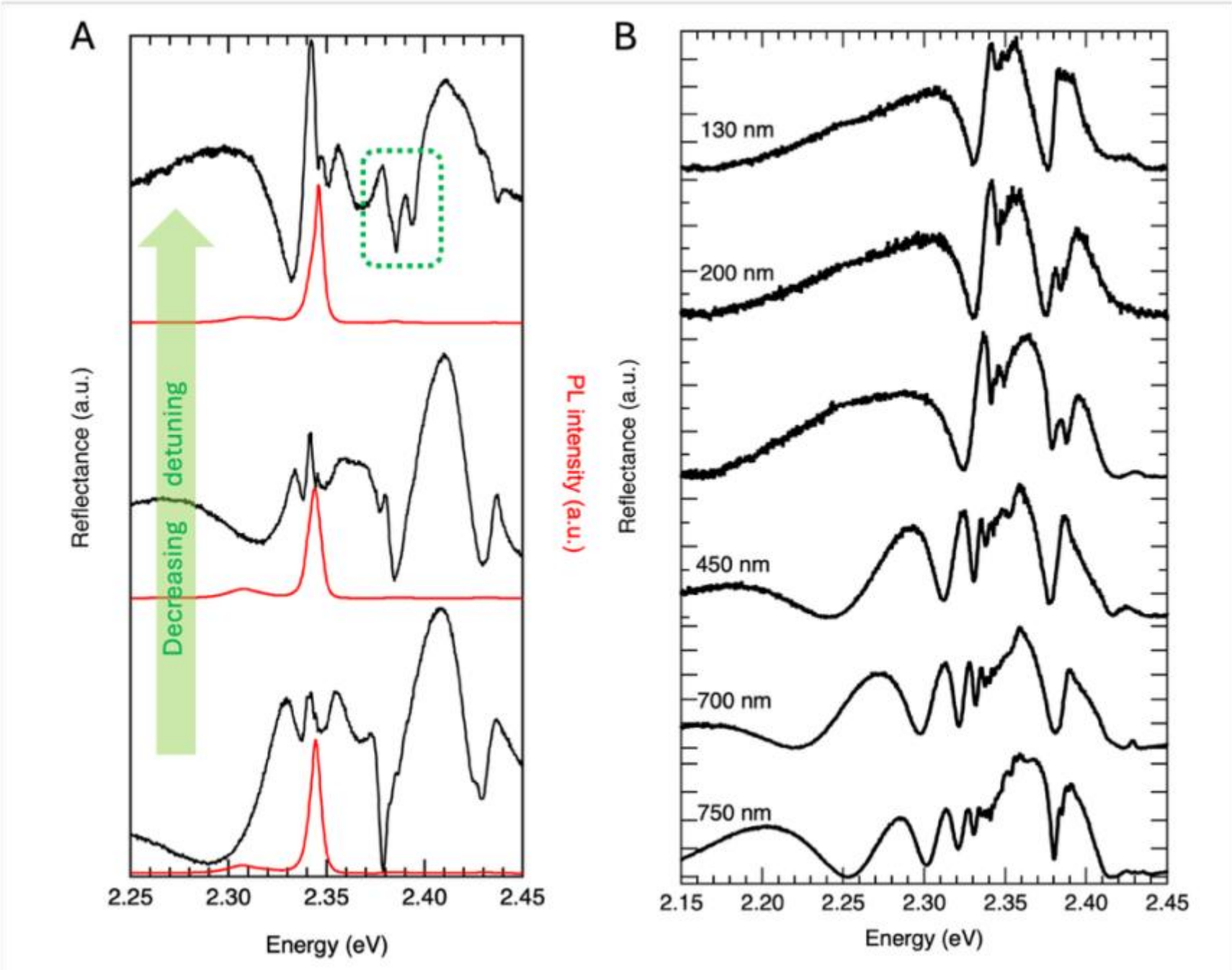

**Figure S13.** A) Reflectance and PL spectra of three microcrystals with decreasing thickness from bottom to top from a different synthesis set. The Fano line shape of the reflectance in the top spectrum and the splitting of the dip at 2.38-2.39 eV are evident. B) Extended set of reflectance spectra related to Figure 5C in the main text. The narrowing of the Reststrahlenband with decreasing microcrystal thickness is evident, in agreement with refs. [3, 4]

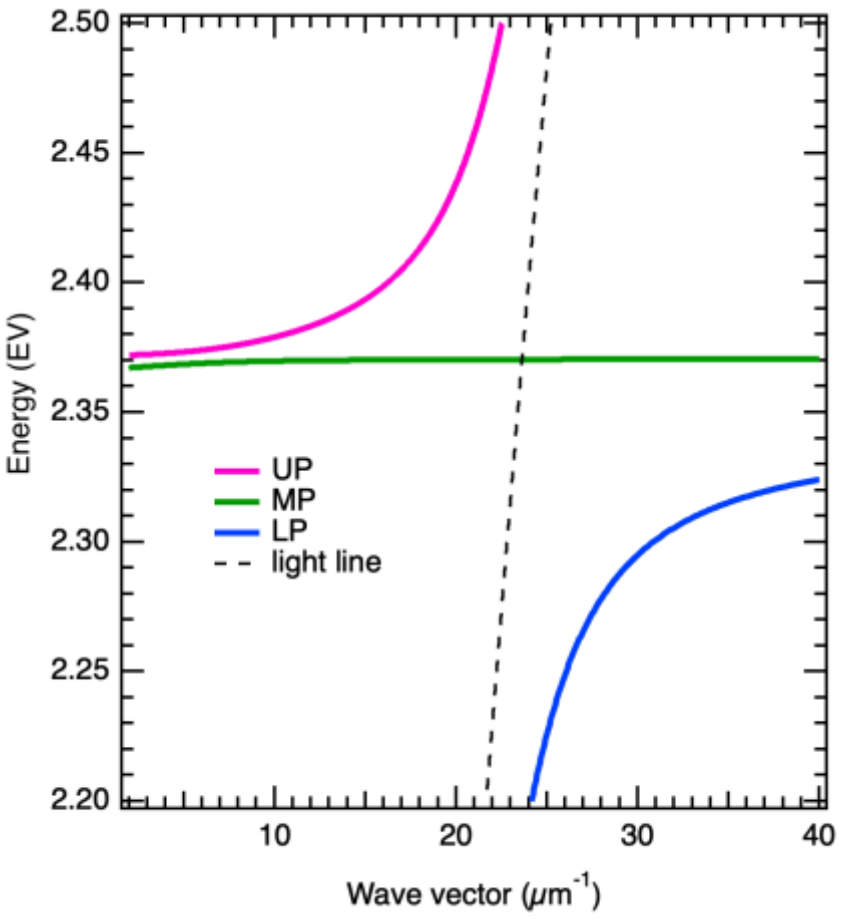

**Figure S14.** Polariton dispersions obtained by applying the 3 x 3 Hamiltonian to the 2D PEPI microcrystal with 200 nm thickness. The phonon-dressed exciton replica is 17.4 meV above $E_T$.

References.